\documentclass[aos]{imsart}

\RequirePackage{amsthm,amsmath,amsfonts,amssymb}
\RequirePackage[numbers]{natbib}
\RequirePackage[colorlinks,citecolor=blue,urlcolor=blue]{hyperref}%% uncomment this for coloring bibliography citations and linked URLs
\RequirePackage{graphicx}%% uncomment this for including figures
\usepackage{mathtools}
\usepackage{kpfonts}
\usepackage{multirow}
\usepackage{subcaption} 
\usepackage{xr}
\startlocaldefs
\theoremstyle{plain}
\newtheorem{theorem}{Theorem}

\newtheorem{lemma}{Lemma}
\theoremstyle{remark}

\newtheorem{assumption}{Assumption}
\newtheorem{algorithm}{Algorithm}
\endlocaldefs
\begin{document}

\begin{frontmatter}
\title{Accounting for nuisance parameter uncertainty in two-stage, doubly robust, and double machine learning estimation}
%\title{A sample article title with some additional note\thanksref{T1}}
%\runtitle{}
%\thankstext{T1}{A sample of additional note to the title.}

\begin{aug}
%%%%%%%%%%%%%%%%%%%%%%%%%%%%%%%%%%%%%%%%%%%%%%%
%% Only one address is permitted per author. %%
%% Only division, organization and e-mail is %%
%% included in the address.                  %%
%% Additional information can be included in %%
\author[A]{\fnms{Minxuan }~\snm{Wu}\ead[label=e1]{wuminxuan@ufl.edu}}
\author[B]{\fnms{Caleb H.}~\snm{Miles}\ead[label=e3]{cm3825@cumc.columbia.edu}}
\and\author[A]{\fnms{Joseph}~\snm{Antonelli}\ead[label=e2]{jantonelli@ufl.edu}}
%%%%%%%%%%%%%%%%%%%%%%%%%%%%%%%%%%%%%%%%%%%%%%
%% Addresses                                %%
%%%%%%%%%%%%%%%%%%%%%%%%%%%%%%%%%%%%%%%%%%%%%%

\address[A]{Department of Statistics, University of Florida\printead[presep={,\ }]{e1,e2}}
\address[B]{Department of Biostatistics, Columbia University\printead[presep={,\ }]{e3}}
\end{aug}

\begin{abstract}
     Inference for two-stage estimators in causal inference often relies on asymptotic approximations that treat nuisance parameter uncertainty as negligible. When nuisance estimators converge slowly or exhibit substantial finite-sample variability, these approximations can lead to invalid inference. We study variance estimation and inference for a broad class of smooth semiparametric functionals with estimated nuisance parameters. We propose a variance estimator and inferential strategy that explicitly accounts for nuisance parameter uncertainty through an estimated sampling distribution of the nuisance estimators. We show that the variance estimator is conservative in finite samples and asymptotically consistent under suitable conditions. When this sampling distribution is unknown, we establish novel theoretical results showing that cross-fitting partially, but not fully, accounts for nuisance-induced variability and may lead to either overestimation or underestimation of uncertainty. We characterize the behavior of standard variance estimators for double machine learning estimators of the average treatment effect. Theoretical and simulation results demonstrate the importance of accounting for nuisance parameter uncertainty and the effectiveness of the proposed approaches.
\end{abstract}

%\begin{keyword}[class=MSC]
%\kwd[Primary ]{???}
%\kwd{???}
%\kwd[; secondary ]{???}
%\end{keyword}

%\begin{keyword}
%\kwd{???}
%\kwd{???}
%\end{keyword}

\end{frontmatter}
%%%%%%%%%%%%%%%%%%%%%%%%%%%%%%%%%%%%%%%%%%%%%%
%% Please use \tableofcontents for articles %%
%% with 50 pages and more                   %%
%%%%%%%%%%%%%%%%%%%%%%%%%%%%%%%%%%%%%%%%%%%%%%
%\tableofcontents

%% new command
\newcommand{\bd}[1]{\boldsymbol{#1}}
\newcommand{\bX}{\bd{X}}
\newcommand{\bx}{\bd{x}}

\newcommand{\bA}{\bd{A}}
\newcommand{\bB}{\bd{B}}
\newcommand{\bb}{\bd{b}}
\newcommand{\bU}{\bd{U}}
\newcommand{\bu}{\bd{u}}
\newcommand{\bbeta}{\bd{\beta}}
\newcommand{\bmu}{\bd{\mu}}
\newcommand{\bSigma}{\bd{\Sigma}}
\newcommand{\Dc}{\mathcal{D}}
\newcommand{\suml}[1]{\sum\limits_{#1}}

\newcommand{\rhohat}{\hat{\rho}}
\newcommand{\Ihat}{\hat{I}}
\newcommand{\Var}{\text{Var}}
\newcommand{\Sc}{\mathcal{S}}
\newcommand{\Cov}{\text{Cov}}
\newcommand{\Cor}{\text{Cor}}

\newcommand{\indep}{\perp\kern-6pt\perp}

\newcommand{\Rs}{\mathbb{R}}

% new command
\newcommand{\bPsi}{\boldsymbol{\Psi}}

\newcommand{\bZ}{\boldsymbol{Z}}
\newcommand{\bV}{\boldsymbol{V}}
\newcommand{\bv}{\boldsymbol{v}}
\newcommand{\bz}{\boldsymbol{z}}

\newcommand{\taudml}[1]{\hat{\tau}_{#1,dml}}
\newcommand{\Zhat}[2]{Z_{#1}(\hat{\bPsi}_{#2})}
\newcommand{\mhat}[2]{\hat{m}_{#1}(\bX_{#2})}
\newcommand{\pihat}[2]{\hat{\pi}_{#1}(\bX_{#2})}

\newcommand{\mast}[2]{m_{#1}^\ast(\bX_{#2})}
\newcommand{\piast}[1]{\pi^\ast(\bX_{#1})}
\newcommand{\Holder}{H\"older}

\newcommand{\Pb}{\mathbb{P}}
\newcommand{\Pc}{\mathcal{P}}

\DeclarePairedDelimiter\abs{\lvert}{\rvert}

\section{Introduction}

Many modern estimators in causal inference and semiparametric 
statistics rely on estimated nuisance parameters, often obtained 
using flexible nonparametric or machine learning methods 
\citep{VanDer2006TMLE,Newey2017Semipara,benkeser_carone_laan_gilbert_2017,Chernozhukov2018DML}. 
Doubly robust (DR) estimation is a prominent example and is widely 
used in the causal inference literature \citep{Bang2005DR,Farrell2015Robust}. Much of its popularity stems from the ability of DR estimators to attain parametric convergence 
rates even when nuisance functions are estimated using flexible approaches with slower convergence rates \citep{Kennedy2016Semi,Chernozhukov2018DML,kennedy2023towards}. This permits valid inference based on asymptotic normality when nuisance functions are estimated at rates faster than $n^{-1/4}$, under suitable regularity conditions. In practice, variance estimation is commonly performed by plugging in the estimated 
nuisance parameters without directly accounting for their uncertainty.

Nuisance functions may converge at rates slower than $n^{-1/4}$, particularly when estimated using highly flexible methods or in high-dimensional settings. For instance, when nuisance function smoothness is low or the covariate dimension is large, even the 
minimax optimal convergence rates for causal estimands can deteriorate and be slower than $n^{-1/2}$ \citep{Robins2009SemiMinimax,Zheng2025PerturbedDML}. Estimation in such regimes has received considerable attention in the causal inference literature 
\citep{Belloni2014HighDim,Farrell2015Robust,Antonelli2018DR,Antonelli2020HighDim,Shin2023Improved}. When nuisance functions converge slowly, commonly used plug-in variance estimators can substantially underestimate the true variance by failing to account for additional variability induced by nuisance parameter estimation. This can lead to invalid inference, including undercoverage of confidence intervals and inflated type I error rates. These issues can also arise in finite samples even when nuisance convergence rates are sufficiently fast, as nuisance parameter uncertainty may not be negligible in finite samples. Importantly, these challenges arise for a broad class of estimands and estimators, including the commonly used double/debiased machine learning (DML) approach \citep{Chernozhukov2018DML}. Note that throughout this manuscript we focus on uncertainty quantification and variance estimation in the presence of nuisance function uncertainty, but another issue that can invalidate inference in scenarios with slow convergence rates of nuisance functions is bias of causal estimators. Addressing such bias is beyond the scope of this article, and we point readers to the literature on higher order influence functions for approaches to address it \citep{robins2008higher}.

It is also common for doubly robust estimators to be combined with cross-fitting, whereby second-stage estimation is performed within each fold using nuisance functions estimated from the remaining folds. Cross-fitting can improve finite-sample performance by mitigating overfitting bias 
\citep{Zheng2011CVTMLE,Newey2017Semipara,Chernozhukov2018DML}. It also plays a central theoretical role in establishing asymptotic normality for many doubly robust and double machine learning estimators under weaker conditions on the estimated nuisance functions. While these properties are well studied, considerably less is understood about the role of cross-fitting in uncertainty quantification when nuisance-induced variability is non-negligible.

In this paper, we make two main contributions to uncertainty quantification and inference for two-stage estimators, with a particular focus on settings where nuisance parameters converge slowly or exhibit substantial finite-sample variability. Our first 
contribution is to propose a variance estimator and inferential strategy for a broad class of smooth semiparametric functionals that explicitly accounts for nuisance parameter uncertainty. We show that our variance estimator is conservative in finite samples and that its bias is asymptotically negligible relative to the true 
variance of the estimator under suitable conditions. This approach relies on an estimate of the sampling distribution of the nuisance estimators, which can often be obtained using Bayesian posterior draws, albeit at additional computational cost. Our second contribution concerns settings where the sampling distribution of 
the nuisance estimators is unknown but cross-fitting is employed. We establish novel theoretical results showing that cross-fitting partially, but not fully, accounts for nuisance parameter uncertainty, and that standard variance estimators can consequently 
either overestimate or underestimate uncertainty in the causal effect of interest. In the special case of the average treatment effect, we explicitly characterize the behavior of these variance estimators and identify settings in which they can yield misleading inferences.

This work is related to several recent developments in variance estimation and inference with estimated nuisance parameters. Existing approaches address invalid inference arising from nuisance parameter estimation in specific settings, including variance underestimation for doubly robust estimators of the average 
treatment effect \citep{Antonelli2018DR} and the conditional average treatment effect \citep{Shin2023Improved}, perturbed double machine learning methods that restore valid inference under slow nuisance convergence \citep{Zheng2025PerturbedDML}, and semiparametric posterior correction approaches \citep{Yiu2025PosteriorCorrection}. In contrast, the present work focuses on variance estimation and inference for a broader class of semiparametric functionals and develops methods that remain valid when nuisance-induced variability is non-negligible, without relying on strong rate conditions or problem-specific estimands.

\section{Notation and setup}\label{sec: notations}
Let $\Pc$ denote a class of probability distributions and $P^\ast$ denote the true data-generating distribution. When there is no ambiguity, we use the superscript "$\ast$" to denote the true value of a parameter. Our objective is to estimate a target estimand 
\[
\tau^\ast = \varphi(P^\ast),
\]
where $\varphi:\mathcal{P}\to\Rs$ is a real-valued functional of $P$ for $P\in\Pc$. For simplicity, we focus on a single parameter, but our results extend to finite-dimensional targets. %Throughout, $\varphi$ is treated abstractly, allowing for different causal interpretations and identification strategies across applications. 
We assume the data-generating distribution contains a potentially infinite-dimensional nuisance component, which we denote by $\bPsi$. Let $\Dc=\{D_1,\ldots,D_n\}$ be i.i.d. observations drawn from $P^\ast$, and let $\Pb_n$ denote the corresponding empirical distribution. We write $\Dc^{(m)}$ for datasets resampled with replacement from the empirical distribution of $\Dc$. While our work is more general and applies to other observed data structures, much of our discussion will focus on the setting with $D_i = (\boldsymbol{X}_i, T_i, Y_i)$ where $T_i$ is a binary treatment $T$, $\boldsymbol{X}_i$ a set of $p$-dimensional covariates, and $Y$ is the outcome of interest.

We consider a general two-stage estimation framework in which 
nuisance parameters are estimated in one subset of the data and 
causal effects are estimated conditionally on these estimates in 
a distinct subset. This framework encompasses a wide variety of 
estimands and estimators.

\begin{algorithm}
\label{alg 1}
Randomly split the data into two independent subsamples, $(\Dc_1,\Dc_2)$, with $|\Dc_1|=n_1$ and $|\Dc_2|=n_2$, and let $\Pb_{n_1}$ and $\Pb_{n_2}$ denote the corresponding empirical measures.
\begin{longlist}
    \item[Step 1]\label{alg: step1} \textbf{Nuisance estimation:} Use $\Dc_1$ to estimate the nuisance parameters $\bPsi$. Let $\hat{\bPsi}$ denote the resulting estimator of $\bPsi$.
    
    \item[Step 2] \textbf{Second-stage estimation:} 
    Let $\Delta(P)$ be a second-stage estimation operator such that,   
    for any $P\in\Pc$, $\Delta(P;\bPsi^\ast)=\varphi(P)$. The estimator of $\tau$ is defined as 
    \[
    \hat{\tau} =\hat{\Delta} = \Delta(\Pb_{n_2};\hat{\bPsi}).
    \]
    
    \item[Step 3]  \textbf{Cross-fitting (optional):} Randomly partition the data into $K$ folds and repeat Steps~1--2 for each fold, using the remaining $K-1$ folds as $\Dc_1$ and the held-out fold as $\Dc_2$. Average the resulting $K$ estimates.
\end{longlist}
\end{algorithm}

Both the nuisance functions and the second-stage estimation operator depend on the estimand and estimator under consideration, as we illustrate in the following section using the average treatment effect (ATE) and the augmented inverse probability weighted (AIPW) estimator. We adopt the sample-splitting framework in Algorithm \ref{alg 1} for theoretical development, as it ensures independence between $\hat{\bPsi}$ and the empirical measure used in second-stage estimation. The inference procedures in Sections \ref{sec: proposed variance estimation method} and \ref{sec: qunatile-based} can also be implemented without sample splitting by estimating $\hat{\bPsi}$ using the full sample $\Dc$ and evaluating $\Delta(\Pb_n;\hat{\bPsi})$. While theoretical analysis of this implementation would generally require additional empirical process conditions, we explore its performance in simulation studies. For many estimators, cross-fitting can alternatively be implemented by constructing cross-fitted pseudo-outcomes and performing second-stage estimation jointly across all observations. We adopt this implementation in our numerical studies where appropriate.

For $K$-fold cross-fitting, let $\{I_k\}_{k=1}^K$ partition 
$\{1,\ldots,n\}$ into $K$ disjoint folds, with $I_{-k}$ denoting 
the complement of $I_k$. For simplicity, we assume equal fold 
sizes $n_g$, so that $n=Kn_g$. We also write 
$\Delta(\Dc_2;\hat{\bPsi})$ in place of 
$\Delta(\Pb_{n_2};\hat{\bPsi})$. For any functional 
$f(\Dc_1,\Dc_2)$, we use $E_{\Dc_1}f$ to denote 
$\int f(\cdot,\Dc_2)dP_{\Dc_1}$, the expectation with respect 
to $\Dc_1$ holding $\Dc_2$ fixed, and define 
$\Var_{\Dc_1}(f)$ analogously. Without subscripts, these 
operators integrate over all random variables.

% To separate different sources of estimation error, we introduce two oracle estimators. The first oracle estimator replaces the estimated nuisance parameters with their true values while retaining the empirical second-stage distribution. It is defined as 
% \begin{equation}
%     \check{\Delta}=\Delta(\Pb_{n_2};\bPsi^\ast).
%     \label{eq: oracle estimator 1}
% \end{equation}
% and its corresponding risk is
% \begin{equation}
%     \check{R}^2=E[(\check{\Delta}-\tau^\ast)^2].
%     \label{eq: risk 1}
% \end{equation}
% The second oracle estimator replaces the empirical distribution with the true data generating distribution while retaining the estimated nuisance parameters. It is defined as 
% \begin{equation}
%     \Tilde{\Delta}=\Delta(P^\ast;\hat{\bPsi}),
%     \label{eq: oracle estimator 2}
% \end{equation}
% where $\hat{\bPsi}$ depends only on the first-stage sample $\Dc_1$, and its risk is \begin{equation}
%     \Tilde{R}^2=E[(\Tilde{\Delta}-\tau^\ast)^2].
%     \label{eq: risk 2}
% \end{equation}

To separate different sources of estimation error, we introduce 
two oracle estimators. The first replaces the estimated nuisance 
parameters with their true values while retaining the empirical 
second-stage distribution. The estimator and its corresponding 
risk are defined as
\begin{equation}
    \check{\Delta}=\Delta(\Pb_{n_2};\bPsi^\ast),\qquad
    \check{R}^2=E[(\check{\Delta}-\tau^\ast)^2].
    \label{eq: oracle estimator 1}
\end{equation}
The second replaces the empirical distribution with the true 
data-generating distribution while retaining the estimated 
nuisance parameters, yielding
\begin{equation}
    \Tilde{\Delta}=\Delta(P^\ast;\hat{\bPsi}),\qquad
    \Tilde{R}^2=E[(\Tilde{\Delta}-\tau^\ast)^2],
    \label{eq: oracle estimator 2}
\end{equation}
where $\hat{\bPsi}$ depends only on the first-stage sample $\Dc_1$.

The first oracle estimator $\check{\Delta}$ is the conventional oracle construction in semiparametric and doubly robust estimation. Asymptotic expansions are typically developed around $\check{\Delta}$ while controlling the error induced by nuisance estimation; see, e.g., \citep{Bickel1998Semipara, Ai2003EfficientEstimation,VanDer2006TMLE,Chernozhukov2018DML,kennedy2023towards,Kennedy2024Review}. In this oracle regime, only variability from second stage estimation plays a role asymptotically. In contrast, we also consider the second oracle estimator $\Tilde{\Delta}$, where the dominant source of variability arises from nuisance estimation. 

\section{Variance estimation with estimated nuisance parameters}
\label{sec: proposed variance estimation method}
This section studies variance estimation and inference for estimators that depend on estimated nuisance parameters. We begin with a motivating example illustrating how ignoring nuisance parameter variability can lead to underestimation of the true variance, and then develop a variance estimator that accounts for this additional source of uncertainty. 

\subsection{Motivating example}
\label{subsec: motiviating example}

We consider the average treatment effect (ATE), 
$\tau^\ast=E[Y(1)-Y(0)]$, where $Y(t)$ is the potential outcome 
under $T=t$. Let $m_t(\bx)=E[Y\mid T=t,\bX=\bx]$ and 
$\pi(\bx)=P(T=1\mid\bX=\bx)$ denote the conditional outcome 
mean and propensity score, respectively. For 
$\bPsi=(\pi,m_0,m_1)$, define the pseudo-outcome
\begin{equation}
    Z(\bPsi)=m_1(\bX)-m_0(\bX)
    +\frac{T\{Y-m_1(\bX)\}}{\pi(\bX)}
    -\frac{(1-T)\{Y-m_0(\bX)\}}{1-\pi(\bX)}.
    \label{eq: AIPW pseudo outcome}
\end{equation}
Under the standard SUTVA, positivity, and no unmeasured 
confounding assumptions, $\tau^\ast=E[Z(\bPsi^\ast)]$.

%  We start with a special case in which the causal estimand is the average treatment effect (ATE), $\tau=E[Y(1)-Y(0)]$, where $Y(t)$ is the the potential outcome under $T=t$. We denote the conditional mean of $Y$ given $T=t,\bd{X}=\bd{x}$ by $m_t(\bx)=E[Y\mid T=t,\bX=\bx]$, and the propensity score by $\pi(\bx)=P(T=1\mid\bX=\bx)$.  Under the standard SUTVA, positivity, and no unmeasured confounding assumptions, $\tau$ can be identified in a variety of ways, but we focus on the following:
%  \begin{align*}
%           \begin{split}
%         E[Y(1) - Y(0)] &= E \Bigg[ \dfrac{TY}{\pi^*(\bX)}+\left(1-\dfrac{T}{\pi^*(\bX)}\right)m_1^*(\bX)-\left(\dfrac{(1-T)Y}{1-\pi^*(\bX)}+\left(1-\dfrac{1-T}{1-\pi^*(\bX)}\right)m_0^*(\bX)\right) \Bigg].
%     \end{split}
%  \end{align*}
% This motivates the following two-stage estimator. First, we can estimate the nuisance parameters $\bPsi=(\pi,m_0,m_1)$ and then construct the following pseudo-outcome:
% \begin{equation}
%      \begin{split}
%         Z(\bPsi)&=\dfrac{TY}{\pi(\bX)}+\left(1-\dfrac{T}{\pi(\bX)}\right)m_1(\bX)-
%         \left(\dfrac{(1-T)Y}{1-\pi(\bX)}+\left(1-\dfrac{1-T}{1-\pi(\bX)}\right)m_0(\bX)\right),
%     \end{split}
%     \label{eq: AIPW pseudo outcome}
% \end{equation}
For second stage estimation, we can define $\Delta: \Pc\to\Rs, \Delta(P;\bPsi)=E_PZ(\bPsi)$. Following Algorithm \ref{alg 1} with these choices of nuisance parameters and second stage estimator, $\Delta(\Pb_{n_2};\hat{\bPsi})$ yields the commonly used doubly robust (DR) estimator
\[
\hat{\tau} = \dfrac{1}{n_2}\suml{i\in I_2} Z_i(\hat{\bPsi}),
\]
where $I_2$ denotes the index set corresponding to $\Dc_2$. This estimator is consistent if at least one of the outcome model $m_t$ or the propensity score $\pi$ is correctly specified. For simplicity, we do not implement cross-fitting here, and we defer discussion of cross-fitting to Section \ref{sec: DML}.

By standard results from semiparametric theory (\citep{Robins1994Semipara,Vaart1998Asymp, Tsiatis2006Semipara}), $\sqrt{n_2}(\hat{\tau} - \tau^*)$ is asymptotically normal with variance 
$\sigma^2_\tau=\Var(Z_i(\bd{\Psi}^\ast))$ under certain regularity conditions. 
In practice this variance is typically estimated using a plug-in estimator obtained by replacing $\bd{\Psi}^\ast$ with consistent estimates; see, for example, \cite{Robins1994Semipara,Chernozhukov2018DML}. Here, without cross-fitting, the plug-in variance estimator is defined as
\begin{equation}
    \hat{\sigma}_{\tau}^2 = \dfrac{1}{n_2-1} \suml{i\in I_2} (Z_i( \hat{\bPsi})-\hat{\tau})^2.
    \label{eq: simple plug-in variance estimator for ATE}
\end{equation}
Under the same regularity conditions, consistency of $\hat{\sigma}_{\tau}^2$ implies that Wald-type confidence intervals constructed using $\hat{\sigma}_{\tau}^2$ are asymptotically valid. Note, however, that the plug-in variance estimator treats the estimated nuisance parameters $\hat{\bPsi}$ as fixed, and therefore does not account for the variability induced by estimating $\hat{\bPsi}$. By the law of total variance, and the fact that observations in $\mathcal{D}_1$ and $\mathcal{D}_2$ are independent, the variance of $\hat{\tau}$ is
\begin{equation}
\Var(\hat{\tau}) = E_{\mathcal{D}_1}\left(\Var_{\mathcal{D}_2}[\hat{\tau}\mid\hat{\bPsi}]\right) + \Var_{\mathcal{D}_1}\left(E_{\mathcal{D}_2}[\hat{\tau}\mid\hat{\bPsi}]\right).
    \label{eq: expectiona of the plug in variance estimator without CF}
\end{equation}
The first term captures variability conditional on the estimated 
nuisance parameters, whereas the second captures additional 
variability induced by nuisance parameter estimation. The plug-in 
variance estimator generally accounts only for the first component, 
potentially leading to substantial variance underestimation when 
flexible nuisance estimators are employed. Even when the second 
component is asymptotically negligible, it can be substantial in 
finite samples. This motivates two strategies: a correction to 
the plug-in variance estimator, developed below, and a hybrid 
bootstrap--Bayesian inference procedure, presented in Section 
\ref{sec: qunatile-based}.

% The first term captures the variability of $\hat{\tau}$ conditional on $\hat{\bPsi}$, and the second term captures the additional variability induced by nuisance parameter estimation. The plug-in variance estimator generally only accounts for the first component of this variability, and as a result, if $\Var_{\mathcal{D}_1}\left(E_{\mathcal{D}_2}[\hat{\tau}\mid\hat{\bPsi}]\right)$ is non-negligible, the plug-in variance estimator may substantially underestimate the true variance. This situation commonly arises when highly flexible nonparametric models are used to estimate the nuisance parameters, leading to substantial variability in $\hat{\bPsi}$. Under suitable regularity conditions, $\Var_{\mathcal{D}_1}\left(E_{\mathcal{D}_2}[\hat{\tau}\mid\hat{\bPsi}]\right)$ is asymptotically negligible, but it can remain non-negligible in finite samples, causing commonly used variance estimators to underestimate the true variability. This observation motivates the development of variance estimation procedures that explicitly account for the second source of variability. In particular, we consider two strategies: a correction to the plug-in variance estimator, developed in the remainder of this section, and a hybrid bootstrap--Bayesian approach to account for variability induced by nuisance parameter estimation, presented in Section \ref{sec: qunatile-based}.

\subsection{A conservative but asymptotically valid approximation for the variance}
\label{subsec: conser and asymptotically valid variance estimator}
In light of the preceding example and building on 
\cite{Shin2023Improved}, we propose 
the following approximation to the true variance that explicitly 
accounts for variability arising from nuisance parameter estimation:
\begin{equation*}
    V^\dagger=\Var_{\Dc_2}\left(\hat{\Delta} \mid \Dc_1\right) + \Var_{\Dc_1}\left(\hat{\Delta}\mid \Dc_2\right)=\Var_{\Dc_2}\left(\hat{\Delta}\right) + \Var_{\Dc_1}\left(\hat{\Delta}\right).
\end{equation*}
The first term is a function of $\hat{\bPsi}$ that accounts for variability in the second stage estimator, without accounting for variability from nuisance parameter estimation. The second term is essentially the variability with respect to $\hat{\bPsi}$ and is a function of the observations in $\mathcal{D}_2$. We justify the use of this approximation by showing that it 
is conservative in expectation, with its conservativeness bounded as follows:
\begin{equation*}
    V^\ast \leq E_{\Dc}(V^\dagger) \leq V^\ast +
    \min\left\{
        E_{\Dc_1}\left(\Var_{\Dc_2}(\hat{\Delta})\right),
        E_{\Dc_2}\left(\Var_{\Dc_1}(\hat{\Delta})\right)
    \right\},
\end{equation*}
where $V^\ast=\Var(\hat{\tau})$ is the true variance of the estimator. 
A proof of these bounds is provided in Supplementary Materials Section 2.

% We first provide justification for using this variance estimator by showing it is conservative in the sense that 
% \begin{equation*}
%     E_{\mathcal{D}}\left(\Var_{\Dc_2}\left(\hat{\Delta}\right) + \Var_{\Dc_1}\left(\hat{\Delta}\right)\right) \geq V^\ast,
%     % \label{eq: conservative equation}
% \end{equation*}
% where $V^* = \text{Var}(\hat{\tau})$ is the true variance of the estimator. Moreover, $\hat{V}$ is not overly conservative as it satisfies
% \begin{equation*}
% % &\leq 2 V- \max\left( \Var_{\Dc_1}\left( E_{\Dc_2}(\hat{\Delta})\right), \Var_{\Dc_2}\left( E_{\Dc_1}(\hat{\Delta})\right)\right)\\
%     \begin{split}
%         E_{\Dc}(\hat{V}) 
%         &\leq V^\ast + \min\left( E_{\Dc_1}\left( \Var_{D_2}(\hat{\Delta})\right), E_{\Dc_2}\left( \Var_{\Dc_1}(\hat{\Delta})\right)\right).
%     \end{split}
% \end{equation*} A formal proof of this conservativeness property is in Appendix \ref{appendix: conservativeness}.

In practice, we must estimate both terms in the approximation in order to construct a variance estimator $\hat{V}$, which requires 
characterizing uncertainty in nuisance parameter estimation to 
estimate $\Var_{\Dc_1}(\hat{\Delta})$. We typically accomplish 
this using posterior distributions of the nuisance parameters 
obtained through Bayesian inference. While non-Bayesian 
implementations are possible, characterizing nuisance estimation 
uncertainty can be particularly challenging in high-dimensional 
or nonparametric settings, precisely where accounting for this 
uncertainty is most important. Bayesian methods offer considerable 
flexibility and a natural means of quantifying uncertainty in 
these settings, albeit at additional computational cost. In Section 
\ref{sec: DML}, we consider variance estimation when the sampling 
distribution of the nuisance estimators is unknown but cross-fitting 
is employed.

% We now describe the implementation of the proposed variance estimator. Note that one of the two terms in this variance estimator corresponds to variability in the estimator due to parameter uncertainty, which requires an estimate of distribution of the nuisance parameter estimates. For this reason, this approach to variance estimation for two stage causal estimators typically relies on fitting nuisance functions within the Bayesian paradigm, given that this will provide a posterior distribution from which to estimate $\Var_{\Dc_1}(\hat{\Delta})$. A non-Bayesian implementation of the proposed variance estimator is in principle possible when the uncertainty in nuisance estimation can be characterized; however, such uncertainty quantification is typically unavailable in high-dimensional settings or when highly flexible nonparameteric estimators are employed. These are exactly the settings, however, for which parameter uncertainty is most important. We do not consider this to be a major drawback as there are many powerful nonparametric or high-dimensional Bayesian approaches to nuisance function estimation, though it does typically come with an increased computational burden. We discuss uncertainty quantification for frequentist estimators that do not have known distributions when we discuss cross-fitting in Section \ref{sec: DML}.

Let $\bPsi^{(b)}$, $b=1,\ldots,B$, denote posterior draws of the 
nuisance parameters. We consider two point estimators: the 
posterior-averaged estimator,
\begin{equation*}
    \hat{\Delta}=\frac{1}{B}\suml{b=1}^{B}
    \Delta(\Dc_2;\bPsi^{(b)}),
\end{equation*}
and the plug-in estimator, which replaces the nuisance parameters 
with their posterior means. Unless otherwise stated, we adopt the 
posterior-averaged estimator for theoretical convenience, although 
both estimators perform similarly in our numerical studies. The 
nuisance-induced variance component, $\Var_{\Dc_1}(\hat{\Delta})$, can then be estimated by
\[
    \frac{1}{B-1}\suml{b=1}^{B}
    \{\Delta(\Dc_2;\bPsi^{(b)})-\hat{\Delta}\}^2,
\]
% Now, assuming we have a posterior distribution of the nuisance parameters, let $\bPsi^{(b)}$ denote the posterior draws for nuisance parameters for $b=1,\ldots,B$. Following Algorithm \ref{alg 1}, there are two possibilities for point estimators of causal effects: 
% \begin{longlist}
%     \item the posterior-averaged estimator, defined as the posterior average value of $\Delta(\Dc_2;\bPsi)$,
%     \begin{equation*}
%         \hat{\Delta}= \frac{1}{B}\suml{b=1}^{B} \Delta(\Dc_2;\bPsi^{(b)}).
%     \end{equation*} 
%     \item the plug-in 
%     estimator, which replaces the nuisance parameters $\bPsi$ with point estimates, taken here to be their posterior means.
% \end{longlist}
% Unless otherwise stated, we adopt the posterior-averaged estimator as it is easier to derive theoretical properties for, though we have seen that in practice both perform very similarly. Under this construction, $\Var_{\Dc_1}(\hat{\Delta})$ can be estimated as
% \[
% \frac{1}{B-1}\suml{b=1}^{B} (\Delta(\Dc_2;\bPsi^{(b)})-\hat\Delta)^2,
% \]
which corresponds to the posterior variance of $\Delta(\Dc_2;\bPsi^{(b)})$. Two common approaches are available for estimating $\Var_{\Dc_2}(\hat{\Delta})$: one can use either the bootstrap variance of $\hat{\Delta}$ with respect to $\Dc_2$, conditional on $\hat{\bPsi}$, or a plug-in variance estimator based on the influence function, such as $\hat{\sigma}_{\tau}^2$ in 
(\ref{eq: simple plug-in variance estimator for ATE}).

\subsection{Sufficient conditions for an asymptotically valid variance approximation}

We say that $V^\dagger$ is an asymptotically valid approximation of $V^\ast$ if $V^\dagger-V^\ast=o_p(V^\ast)$. Therefore, if a confidence interval constructed using the true variance $V^\ast$ is asymptotically valid, then the corresponding confidence interval obtained by replacing $V^\ast$ with $V^\dagger$ is also asymptotically valid. In particular, this includes Wald-type confidence intervals based on normal approximations, provided that the associated estimator is asymptotically normal. The conditions under which $V^\dagger$ satisfies this property are established in the following subsection.

Next, we present two sets of regularity conditions under which the proposed variance approximation is asymptotically valid. These correspond to notions of oracle efficiency with respect to two distinct oracles. %One set is based on oracle efficiency, while the other is based on second oracle efficiency.

\begin{assumption}[First oracle efficiency]
    $\hat{\Delta}$ satisfies the following:
    \[
    \hat{\Delta}-\check{\Delta}=o_p(\check{R}),
    \]
    where $\check{\Delta}$ and $\check{R}$ are defined in (\ref{eq: oracle estimator 1}).
    \label{assump: oracle efficient}
\end{assumption}

Assumption \ref{assump: oracle efficient} requires that $\hat{\Delta}$ achieves oracle efficiency, in the sense that its asymptotic behavior matches that of the oracle estimator $\check{\Delta}$ constructed with known nuisance parameters. This notion of oracle efficiency is discussed in \cite{kennedy2023towards}, where sufficient conditions are provided under which it holds for a broad class of semiparametric estimators. When oracle efficiency fails, the variability induced by nuisance parameter estimation may dominate the overall variability, which we formalize through a second oracle efficiency assumption.
\begin{assumption}[Second oracle efficiency] \label{assump: oracle efficient 2}
    $\hat{\Delta}$ satisfies the following:
    \begin{align*}
    \hat{\Delta}-\Tilde{\Delta}=o_p(\Tilde{R}),
    \end{align*}
    where $\tilde{\Delta}$ and $\tilde{R}$ are defined in (\ref{eq: oracle estimator 2}).
\end{assumption}
Under this assumption, the variability induced by nuisance parameter estimation constitutes the dominant contribution to the asymptotic variance and therefore must be accounted for. This can occur when nuisance functions are estimated at slower rates than what is required for first oracle efficiency to hold. Neither Assumption \ref{assump: oracle efficient} nor 
Assumption \ref{assump: oracle efficient 2} need hold 
when the two sources of variability are of comparable magnitude. In such settings it is difficult to show asymptotic validity of the proposed variance approximation, but the results in the previous section showing conservativeness of the variance approximation continue to hold. 

\begin{assumption}[Negligible bias]
    The bias of $\hat{\Delta}$ is asymptotically negligible relative to its standard deviation, i.e.,
    \[
    E_{\Dc}(\hat{\Delta})-\tau^\ast=o(\sqrt{V^\ast}),
    \]
    where $E_{\Dc}$ denotes expectation with respect to the full data $\Dc$.
    \label{assump: negligible bias}
\end{assumption}

Assumption \ref{assump: negligible bias} ensures that the bias of $\hat{\Delta}$ is asymptotically negligible relative to its variability and therefore does not affect the asymptotic validity of inference on $\tau^\ast$. In the DR literature, the leading bias term typically involves a product of nuisance estimation errors. Consequently, this assumption can be satisfied when the product of the estimation errors of the outcome and propensity score models converges to zero at a rate faster than $\sqrt{V^\ast}$, allowing for trade-offs between the convergence rates of the two nuisance estimators.

\begin{assumption}[First uniformly integrable]
    $(\hat{\Delta}-\check{\Delta})^2/\check{R}^2$ is uniformly integrable.
    \label{assump: uniform integrability}
\end{assumption}

\begin{assumption}[Second uniformly integrable]
    $(\hat{\Delta}-\Tilde{\Delta})^2/\Tilde{R}^2$ is uniformly integrable.
    \label{assump: uniform integrability 2}
\end{assumption}

Assumption \ref{assump: uniform integrability} ensures that 
$\hat{\Delta}-\check{\Delta}=o(\check{R})$ implies the 
second-moment bound
$E\{(\hat{\Delta}-\check{\Delta})^2\}=o(\check{R}^2)$.
It rules out rare but extreme estimation errors that dominate 
the second moment and holds, for example, when the normalized 
squared error has uniformly controlled tails (e.g., bounded higher moments). Assumption \ref{assump: uniform integrability 2} 
serves an analogous purpose for the second oracle estimator.
% Assumption \ref{assump: uniform integrability} ensures that the probabilistic convergence $\hat{\Delta}-\check{\Delta}=o_p(\check{R})$ implies the corresponding second-moment bound,  \[
% E(\hat{\Delta}-\check{\Delta})^2=o_p(\check{R}^2).
% \] This condition rules out situations where $\hat{\Delta}-\check{\Delta}$ is typically small but occasionally take extremely large values that dominate the second moment. A sufficient condition for Assumption \ref{assump: uniform integrability} is that $(\hat{\Delta}-\check{\Delta})^2/V^*$ admits a uniform upper bound. More generally, the assumption holds whenever the normalized squared error has uniformly controlled tails (e.g., bounded higher moments). Assumption \ref{assump: uniform integrability 2} serves an analogous purpose, but in terms of the second oracle estimator $\Tilde{\Delta}$ and its risk $\Tilde{R}^2$. 
The following results establish the asymptotic validity of the proposed variance approximation under the above regularity conditions.
\begin{theorem}
    Under Assumptions \ref{assump: oracle efficient}, \ref{assump: negligible bias}, and \ref{assump: uniform integrability}, the variance approximation $V^\dagger$ is asymptotically valid in the sense that $V^\dagger-V^\ast=o_p(V^\ast)$.\label{thm: asymp validity of variance etimator 1}
\end{theorem}

\begin{theorem}
    Under Assumptions \ref{assump: oracle efficient 2}, \ref{assump: negligible bias}, and \ref{assump: uniform integrability 2}, the variance approximation $V^\dagger$ is asymptotically valid in the sense that $V^\dagger-V^\ast=o_p(V^\ast)$.\label{thm: asymp validity of variance etimator 2}
\end{theorem}

Theorems \ref{thm: asymp validity of variance etimator 1} and \ref{thm: asymp validity of variance etimator 2} establish asymptotic validity of the proposed variance approximation in settings where the variability induced by nuisance parameters is either asymptotically negligible or asymptotically dominant. In practice, constructing a variance estimator $\hat{V}$ requires estimating the two components of $V^\dagger$. The conclusions of these theorems extend to $\hat{V}$ provided that $\hat{V}-V^\dagger=o_p(V^\ast)$. A sufficient condition is that each of the two components of $V^\dagger$ is estimated with error that is asymptotically negligible relative to $V^\ast$. For $\Var_{\Dc_2}(\hat{\Delta})$, this condition can typically be satisfied using standard variance estimation techniques applied conditionally on the first-stage nuisance estimates. Establishing this property for $\Var_{\Dc_1}(\hat{\Delta})$ is more challenging and, in our Bayesian implementation, requires additional conditions ensuring that the posterior distribution adequately characterizes the sampling variability induced by nuisance parameter estimation. Although establishing such conditions for flexible nuisance estimators is beyond the scope of this work, our numerical studies demonstrate that incorporating this component can substantially improve variance estimation relative to approaches that ignore nuisance parameter uncertainty.

\section{Quantile-based confidence intervals}\label{sec: qunatile-based}
The variance estimator proposed in the previous section alleviates 
potential variance underestimation, but inference requires knowledge 
of the asymptotic distribution of $\hat{\Delta}$. We now introduce 
an alternative strategy that does not require such knowledge and 
can still yield asymptotically valid inference, albeit typically 
with wider confidence intervals. Closely related work by 
\cite{Yiu2025PosteriorCorrection} proposes inference based on a 
corrected posterior distribution. Their theoretical development 
focuses on settings without sample splitting and establishes 
Bernstein--von Mises-type results within the regime of first 
oracle efficiency. In contrast, our results rely on sample splitting 
and extend to the regime of second oracle efficiency under suitable 
conditions, including negligible bias relative to the estimator's 
standard deviation. The latter results are presented in 
Supplementary Material Section 1.

% In the previous section, we proposed a variance estimator that alleviates potential underestimation of the true variance. However, asymptotically valid inference under this approach requires $\hat{\Delta}$ to be asymptotically normal or to have a known asymptotic distribution. In this section, we introduce an alternative strategy that does not rely on a known asymptotic distribution, yet can still yield asymptotically valid inference in certain settings. Although this approach can enable valid inference in settings where a tractable asymptotic distribution may be unavailable, it typically produces wider confidence intervals, and is therefore more conservative than the confidence intervals developed in the previous section. Closely related work can be found in \cite{Yiu2025PosteriorCorrection}, which proposes a novel approach based on a corrected posterior distribution. There are several differences between their framework and the one presented here. First, their theoretical development focuses on settings without sample-splitting, whereas our results are established under a sample-splitting or cross-fitting framework. Second, their work falls entirely within the regime of first oracle efficiency, establishing Bernstein–von Mises-type results. In contrast, we show that under certain conditions, such as the estimator having negligible bias relative to its variance, we can obtain valid inference under second oracle efficiency, which arises when variability induced by nuisance estimation dominates. 

\subsection{Construction of quantile-based confidence intervals}
\label{subsec: construction of quantile CI}
The proposed procedure incorporates both second-stage sampling 
variability and nuisance parameter uncertainty by combining 
resampled second-stage datasets with posterior draws from the 
Bayesian nuisance model. We construct a quantile-based 
$1-\alpha$ confidence interval 
$CI_\alpha(\hat{\Delta})=[L_\alpha(\hat{\Delta}),
U_\alpha(\hat{\Delta})]$ using the empirical $\alpha/2$ and 
$1-\alpha/2$ quantiles of the collection
\[
    \{\Delta(\Dc_2^{(m)};\bPsi^{(b)}):
    m=1,\ldots,M;\ b=1,\ldots,B\}.
\]
Resampling of $\Dc_2$ is not essential: if a valid inferential 
procedure is available for the second-stage estimator conditional 
on fixed nuisance parameters, one can instead simulate from 
the corresponding estimated sampling distribution for each 
posterior draw $\bPsi^{(b)}$ and construct the interval analogously.

\subsection{Asymptotic validity of quantile-based confidence intervals}

We establish the asymptotic frequentist validity of the proposed confidence intervals under first oracle efficiency, deferring the results for second oracle efficiency to Supplementary Material Section 1. For simplicity, we assume $n_1=n_2=n/2$, although 
equal sample sizes are not required. Throughout, we let $\Pb_{n_2}$ be the empirical distribution of  $\Dc_2$ and let $\Pi(\cdot\mid\Dc_1)$ denote the posterior distribution of $\bPsi$.
\begin{assumption}[Asymptotically Valid Stage 2 Inference]
    %Conditional on $\bPsi=\bPsi^*$, 
    When $\bPsi$ is fixed at $\bPsi^*$, there exists a non-degenerate, continuous limiting distribution $F$ and a sequence $\delta_n\to\infty$ such that 
            \[
            \begin{split}
                &\delta_n\left(\check{\Delta}-\Delta(P^\ast;\bPsi^\ast)\right)\overset{d}{\to}F,
            \end{split}
            \]
            where the convergence in distribution is with respect to the true data-generating distribution of the second-stage sample. Further, for any $t\in\Rs$, 
            \[
            \Pb_{n_2}\left(\delta_n(\Delta(\Dc_2^{(m)};\bPsi^\ast)-\Delta(\Dc_2;\bPsi^\ast))\leq t\right)\overset{P^\ast}{\to}F(t).
            \]

            % conditional on $\Dc_2$, the bootstrap distribution of $\delta_n(\Delta(\Dc_2^{(m)};\bPsi^\ast)-\Delta(\Dc_2;\bPsi^\ast))$ consistently estimates the sampling distribution of $\delta_n\left(\Delta(\Dc_2;\bPsi^\ast)-\Delta(P^\ast;\bPsi^\ast)\right)$.

    \label{assump: asymptotically valid stage 2 inference}
\end{assumption}

Assumption \ref{assump: asymptotically valid stage 2 inference} 
requires that, given the true nuisance parameters, the resampling 
distribution consistently approximates the limiting distribution 
of the second-stage estimator. Such conditions are standard in 
bootstrap-based inference and hold under suitable regularity 
conditions for asymptotically linear or Hadamard differentiable 
functionals \citep{vandervaart1998asymptotic,kosorok2008introduction}.

Now we must make an additional assumption to ensure that a similar result holds when the true parameters are replaced with posterior draws. For each realized $\Dc$, we define the conditional joint distribution
\[
P^\dagger(\cdot):= \Pb_{n_2}(\cdot)\otimes\Pi(\cdot\mid\Dc_1).
\]

\begin{assumption}
    Let $\bPsi\sim\Pi(\cdot\mid \Dc_1)$. There exist a sequence $\lambda_n=o(\delta_n^{-1})$ and a constant $C>0$ such that
    \[
    P^\dagger(|\Delta(\Dc_2^{(m)};\bPsi)-\Delta(\Dc_2^{(m)};\bPsi^\ast)|\leq C\lambda_n)\overset{P^\ast}{\to}1.
    \]
    
    \label{assump: uniform upper bounds for stage 1}
\end{assumption}

Assumption \ref{assump: uniform upper bounds for stage 1} ensures 
that replacing the true nuisance parameters with posterior draws 
induces an error that is asymptotically negligible relative to 
the scale $\delta_n^{-1}$. Consequently, second-stage variability 
dominates the variability of $\Delta(\Dc_2^{(m)};\bPsi^{(b)})$. 
Such a condition is typically satisfied for doubly robust 
estimators, including those based on orthogonal scores, when 
the nuisance functions contract sufficiently quickly. This 
requirement is closely related to first oracle efficiency, but 
imposes the corresponding negligibility condition on the 
resampled estimators and posterior draws. The following theorem 
establishes the asymptotic frequentist validity of the proposed 
confidence interval.
% Assumption \ref{assump: uniform upper bounds for stage 1} ensures that, under the conditional joint law $P^\dagger$, the discrepancy induced by replacing the true nuisance parameters $\bPsi^\ast$ with a posterior draw $\bPsi$ is asymptotically negligible relative to the scale $\delta_n^{-1}$.  In particular, the empirical analog of $|\hat{\Delta}-\check{\Delta}|$, namely $|\Delta(\Dc_2^{(m)};\bPsi^{(b)})-\Delta(\Dc_2^{(m)};\bPsi^\ast)|$, is of order $o(\delta_n^{-1})$ under the conditional joint distribution $P^\dagger$. This condition guarantees that the dominant source of variability in $\Delta(\Dc_2^{(m)};\bPsi^{(b)})$ arises from the second stage, so that nuisance-induced fluctuations do not distort the empirical quantiles used to construct the confidence interval. Such a requirement is typically satisfied for doubly robust type estimators, including estimators based on orthogonal scores, when the nuisance functions contract at sufficiently fast rates, so that the perturbation induced by replacing $\bPsi^\ast$ with $\bPsi^{(b)}$ remains asymptotically negligible at the scale $\delta_n^{-1}$. This is closely related to the assumption that the estimator is first oracle efficient and should not be viewed as a strong assumption if one is already assuming first oracle efficiency. Under these conditions, the following theorem establishes the asymptotic frequentist validity of the proposed quantile-based confidence interval.
\begin{theorem}
    \label{thm: asymp validity of quantile-based}Suppose that Assumptions \ref{assump: asymptotically valid stage 2 inference} and \ref{assump: uniform upper bounds for stage 1} hold. Then the quantile-based confidence interval $CI_\alpha(\Hat{\Delta})$ attains $1-\alpha$ frequentist coverage for $\tau^\ast$, i.e., $P^\ast(\tau^\ast\in CI_\alpha(\Hat{\Delta}))\to1-\alpha$.
\end{theorem}

In Supplementary Materials Section 1, we derive similar results under analogous assumptions in the second oracle efficiency setting. While similar, the assumptions are stronger in that setting because they impose that the bias of the estimator is negligible. This is difficult to verify in settings where nuisance functions contract slowly, and controlling this bias would likely require the use of higher order influence functions, which is beyond the scope of this article. We view our procedure as having the potential to provide valid inference in such difficult settings, but at the very least provides more conservative inference than analogous approaches that ignore parameter uncertainty.

\section{Cross-fitting and variance estimation in DML}
\label{sec: DML}

The inferential strategies developed in the previous sections require an estimate of the uncertainty associated with nuisance parameter estimation, which can be difficult to obtain for frequentist estimators in semiparametric causal inference. Given the widespread use of such estimators, it is important to understand how nuisance parameter uncertainty affects inference in this setting. We focus on double machine learning (DML) estimators employing $K$-fold cross-fitting, although similar ideas may apply to other doubly robust estimators. We show that cross-fitting plays a role in uncertainty quantification in addition to its established roles in mitigating overfitting bias and facilitating theoretical analysis. Specifically, cross-fitting accounts for some of the variability induced by nuisance parameter estimation, despite not explicitly targeting this source of variability. In the context of the average treatment effect, we characterize when standard cross-fitted variance estimators overestimate or underestimate the true variance and investigate how this depends on the number of 
folds $K$. Our results highlight that choices of $K$ that perform well for point estimation need not yield reliable uncertainty quantification, as further illustrated in Section \ref{sec: simulations and empirical analysis}.

\subsection{A brief review of DML}

Double/debiased machine learning (DML), formalized as a general framework in \citep{Chernozhukov2018DML}, provides a means of estimating low-dimensional treatment or structural parameters in the presence of high-dimensional nuisance parameters. It combines Neyman orthogonality with cross-fitting to mitigate the impact of regularization bias and overfitting, thereby enabling valid inference with flexible, potentially high-dimensional, first-stage estimators under appropriate regularity conditions. These ideas build upon a rich literature on semiparametric efficiency theory and influence-function-based estimation 
\citep{Begun1983,Bickel1993,Pfanzagl1982,VanDerVaart1998,Tsiatis2006,kosorok2008introduction}, as well as earlier developments in doubly robust estimation \citep{Robins1994,Scharfstein1999,BangRobins2005}. DML is also closely related to earlier work on targeted maximum likelihood estimation and its cross-validated variants 
\citep{VanDerLaanRubin2006,ZhengVanDerLaan2011}. Owing to its generality and favorable theoretical properties, DML has been widely adopted in econometrics and statistics; see, for example, 
\citep{Yang2020DML_GB,Semenova2021DML_CATE,Farbmacher2022DML_mediation,Ling2024DML_application1}. 
Two implementations of DML are commonly considered. DML1 
constructs an estimator within each fold by solving the Neyman 
orthogonal score equation using nuisance parameters estimated 
from the complementary sample, and then averages the resulting 
estimators. DML2 instead averages the fold-specific score 
equations and constructs a single estimator based on the 
aggregated score.
% For DML, two implementations are typically considered:
% \begin{longlist}
%     \item[DML1:] For each fold, construct an estimator based on the Neyman orthogonal score equation using nuisance parameters trained on the complementary sample, and then average the resulting estimators across all folds.

%     \item[DML2:] Average Neyman orthogonal score equations obtained from each fold and construct a single estimator based on the aggregated score.
% \end{longlist}
For both implementations, the following variance estimator has been proposed \citep{Chernozhukov2018DML}:
\begin{equation*}
    \hat{J}_0^{-1}\dfrac{1}{K} \suml{k=1}^K \mathbb{E}_{n,k}[\psi(D;\hat{\tau},\hat{\bPsi}_{k})\psi(D;\hat{\tau},\hat{\bPsi}_{k})^T](\hat{J}_0^{-1})^T,
\end{equation*}
where $K$ is the number of folds, $\hat{\bPsi}_k$ is the estimator of nuisance parameters using $I_{-k}$, $\psi(\cdot)$ is a Neyman orthogonal score, and
\[
\hat{J}_0=\dfrac{1}{K} \suml{k=1}^K \partial_{\tau}\mathbb{E}_{n,k}[\psi(D;\hat{\tau},\hat{\bPsi}_{k})].
\]

\subsection{Special case of the ATE}
To illustrate how the standard DML variance estimator treats variability arising from nuisance parameter estimation, we focus on the average treatment effect (ATE) as a running example. For the ATE, we consider the Neyman orthogonal score in its doubly robust form,
\[
\psi(D_i;\tau,\bPsi)=Z_i(\bPsi)-\tau,
\]
where $\tau = E_P[E_P(Y\mid T=1, \boldsymbol{X})-E_P(Y\mid T=0, \boldsymbol{X})\}]$, $P\in\Pc$. In this setting, DML1 and DML2 coincide, as averaging the score equations and averaging the resulting estimators lead to the same estimator. The resulting DML estimator is given by
\[
\hat{\tau}_{dml}=\dfrac{1}{Kn_g}\suml{k=1}^K\suml{i\in I_k}Z_i(\hat{\bPsi}_k),
\]
with the corresponding cross-fitted variance estimator being
\[
\hat{\sigma}^2_{cf}=\dfrac{1}{n-1}\suml{k=1}^K\suml{i\in I_k}(Z_i(\hat{\bPsi}_k)-\hat{\tau}_{dml})^2.
\] In \citep{Chernozhukov2018DML}, the variance estimator is normalized with $n$ rather than $n-1$, though this alternative normalization does not affect our theoretical conclusions.

% Note that here we use $n-1$ in the denominator to ensure consistency with the simulation results.

% \begin{remark}
%      {\color{blue} I don't think this needs to be a formal remark. }

% \end{remark}

\subsubsection{Variance decomposition}
Let $\hat{\tau}_{k,dml}=\frac{1}{n_g}\sum_{i\in I_k}Z_i(\hat{\bPsi}_k)$ denote the fold-specific estimator. Considering the standard ANOVA-type decomposition into between-fold and within-fold variances, the cross-fitted variance estimator can be written as 
\[
\hat{\sigma}^2_{cf}=\dfrac{n-K}{n-1}\hat{\sigma}_{w}^2 + \dfrac{K-1}{n-1}\hat{\sigma}_{b}^2,
\] where 
\[
\hat{\sigma}_{w}^2 = \dfrac{1}{K(n_g-1)}\suml{k=1}^K\suml{i\in I_k}\left(Z_i(\hat{\bPsi}_k)-\hat{\tau}_{k,dml}\right)^2 \quad \text{and} \quad \hat{\sigma}_{b}^2=\dfrac{1}{K-1}\suml{k=1}^K n_g(\hat{\tau}_{k,dml}-\hat{\tau}_{dml})^2
\]
denote the between-fold variance and the within-fold variance, respectively. The DML variance estimator is therefore a weighted average of $\hat{\sigma}_{b}^2$ and $\hat{\sigma}_{w}^2$. Holding these two components fixed, the relative contribution of the between-fold term $\frac{K-1}{n-1}\hat{\sigma}_{b}^2$ increases with the number of folds $K$. 

In Theorem 3.1 of \citep{Chernozhukov2018DML}, the target variance corresponds to the asymptotic variance of the score evaluated at the true nuisance parameters,
\[
\sigma^2_{asym}=E\left(Z_i(\bPsi^\ast)-\tau^\ast\right)^2=\Var(Z_i(\bPsi^\ast)).
\] 
In the DML literature, five- or ten-fold cross-fitting is commonly used, and therefore for large sample sizes, the within-fold variance $\hat{\sigma}^2_w$ typically dominates the DML variance estimator.

\subsubsection{The importance of cross-fitting}

The within-fold variance $\hat{\sigma}_w^2$ is generally the dominant component of $\hat{\sigma}^2_{cf}$, and the within-fold variance at first appears to ignore variability induced by nuisance parameter estimation, since it amounts to an average of variance estimators from each fold that simply take the variance of the influence function at the estimated nuisance parameters. We discussed in Section \ref{subsec: motiviating example} that under sample splitting, but without cross-fitting, such a plug-in variance estimator systematically underestimates the true variance by omitting variability from nuisance parameter estimation. Here we show that cross-fitting does indeed alleviate this underestimation by incorporating
the between-fold variance, though cannot fully address this issue in general. 

To quantify how much of the variability induced by nuisance parameter estimation is recovered, we examine the expected values of $\hat{\sigma}_w^2$ and $\hat{\sigma}_b^2$. First, define the correlation between fold-specific estimators as $\Cor(\hat{\tau}_{k,dml},\hat{\tau}_{l,dml})=\rho_K$ for $k\neq l$, where the subscript $K$ indicates the dependence on $K$. The expected within-fold variance is given by
% For simplicity, assume that
% \[
% E[Z_i(\hat{\bPsi}_k)]=\tilde{\tau},\quad \text{for all } k\text{ and }i\in I_k.
% \] 
% {\color{blue} The fold specific estimator should be defined earlier when you first use it. }
\[
\begin{split}
    E[\hat{\sigma}_w^2]
    &=  E\Var\left[Z_i(\hat{\bPsi}_k)|\hat{\bPsi}_k\right],
\end{split}
\]
while the expected between-fold variance is 
% \[
% \begin{split}
%     E[\hat{\sigma}_b^2]&=\frac{K}{K-1}\left\{E\Var[Z_i(\hat{\bPsi}_k)\mid \hat{\bPsi}_k]+n_g\left(\Var E[Z_i(\hat{\bPsi}_k)\mid \hat{\bPsi}_k]-\Var(\hat{\tau}_{dml})\right) \right\}.
% \end{split}
% \]
\[
\begin{split}
    E[\hat{\sigma}_b^2]&=(1 - \rho_K) \left(E\Var[Z_i(\hat{\bPsi}_k)\mid \hat{\bPsi}_k]+n_g\Var E[Z_i(\hat{\bPsi}_k)\mid \hat{\bPsi}_k] \right)
\end{split}
\]
Proofs of these results can be found in Supplementary Materials Section 3. The within-fold variance essentially captures the first term in (\ref{eq: expectiona of the plug in variance estimator without CF}), the expected conditional variance given the estimated nuisance parameters, whereas the between-fold variance incorporates part of the second term in (\ref{eq: expectiona of the plug in variance estimator without CF}), which is the variance of the conditional expectation given the estimated nuisance parameters.  Combining the previous results, we obtain the following expression for the expected variance estimator from cross-fitting:
\begin{equation*}
    \begin{split}
        E[\hat{\sigma}^2_{cf}]
        &=\bigg(\dfrac{n-K}{n-1}+\dfrac{K-1}{n-1}(1-\rho_K)\bigg)E\Var\left[Z_i(\hat{\bPsi}_k)|\hat{\bPsi}_k\right]+\\
        &\qquad \dfrac{n-n_g}{n-1}(1-\rho_K)\Var E[Z_i(\hat{\bPsi}_k)\mid \hat{\bPsi}_k].
    \end{split}
    % \label{eq: E of var est of dml cf 2}
\end{equation*}
To understand the extent to which cross-fitting over or under-estimates the true variability of $\hat{\tau}_{dml}$, we can compare $ E[\hat{\sigma}^2_{cf}]$ with $n \Var(\hat{\tau}_{dml})$. To simplify the expression for the difference and provide more intuition, we will work in the setting where $n$ is large and therefore constants such as $n$, $n-1$, or $n-K$ can be treated as approximately equivalent, and we can remove terms that necessarily converge to zero. Doing so leads to the following discrepancy:
\begin{align*}
     E[\hat{\sigma}^2_{cf}] - n \Var(\hat{\tau}_{dml}) &\approx -  \rho_K(K-1)  E\Var\left[Z_i(\hat{\bPsi}_k)|\hat{\bPsi}_k\right] \\
     &- n_g (1 + \rho_K (K-1)) \Var E[Z_i(\hat{\bPsi}_k)\mid \hat{\bPsi}_k].
\end{align*}
Under first oracle efficiency, which occurs when nuisance functions are estimated at sufficiently fast rates, we have that $\Var E[Z_i(\hat{\bPsi}_k)\mid \hat{\bPsi}_k] = o(1/n)$, which means the second term disappears since $n_g = n/K$. In what follows, we also show that $\rho_K$ converges to zero asymptotically, which shows that the cross-fitted variance estimator is asymptotically unbiased under first oracle efficiency. One can still obtain bias in finite samples as $\rho_K$ can be nonzero and $\Var E[Z_i(\hat{\bPsi}_k)\mid \hat{\bPsi}_k]$ may be non-negligible in such settings. Under second oracle efficiency, it is quite possible for $\Var E[Z_i(\hat{\bPsi}_k)\mid \hat{\bPsi}_k]$ to not be negligible even asymptotically, and as we see in the following paragraph, $\rho_K$ may not converge to zero in such settings either, which would lead to substantial under-estimation of variability. Overall, this reveals  two sources of bias in the cross-fitted variance estimator. Positive cross-fold correlation leads to variance underestimation, whereas negative correlation can lead to overestimation if its magnitude is sufficient to offset the unrecovered nuisance-induced variability. Even when $\rho_K=0$, the variance estimator underestimates the true variance whenever the nuisance-induced variability is non-negligible. Increasing $K$ 
does not necessarily increase the bias, since both $\rho_K$ 
and nuisance-induced variability depend on $K$. The quantity 
$(K-1)\rho_K$ is therefore particularly important for 
understanding the role of cross-fold dependence in uncertainty 
quantification.

Next, given its importance to uncertainty quantification, we discuss the asymptotic behavior of the aforementioned correlation $\rho_K$ under both first oracle efficiency and second oracle efficiency. For simplicity of notation, let $V_k$ represent $\Var(\hat{\tau}_{k,dml})$ for $k=1,2,\ldots,K$. Further, let $\check{\Delta}(\Dc_k)$ be the oracle estimator that uses the true nuisance functions applied only to fold $k$, and similarly let $\Tilde{\Delta}(\hat{\bPsi}_k)$ be a second oracle estimator that uses the estimated nuisance functions for fold $k$, but with a known data generating distribution. Under first oracle efficiency and suitable regularity conditions, $\hat{\tau}_{k,dml}=\check{\Delta}(\Dc_k)+o(\sqrt{V_k})$. Hence, asymptotically, $\rho_K=\Cor(\check{\Delta}(\Dc_k),\check{\Delta}(\Dc_l))+o(1)=o(1)$. %, that is, $\rho$ converges to zero. 
Under second oracle efficiency and suitable regularity conditions, $\hat{\tau}_k=\Tilde{\Delta}(\hat{\bPsi}_k)+o(\sqrt{V_k})$. Therefore, asymptotically, $\rho_K=\Cor(\Tilde{\Delta}(\hat{\bPsi}_k),\Tilde{\Delta}(\hat{\bPsi}_l))+o(1)$. For $K>2$, the first-stage samples $\Dc_{-k}$ and $\Dc_{-l}$ 
share a proportion $(K-2)/(K-1)$ of their observations. This 
overlap may induce positive dependence between the corresponding 
second oracle estimators, so that cross-fold correlations need 
not vanish asymptotically. The precise limiting behavior depends 
on the nuisance estimation procedure and the problem under 
consideration. In either oracle efficiency regime, cross-fold 
correlations can be non-negligible in finite samples, as 
illustrated empirically in Section 
\ref{sec: simulations and empirical analysis}.

These results clarify the role and limitations of cross-fitting 
in uncertainty quantification. Although cross-fitting incorporates 
some nuisance-induced variability, it does not generally recover 
the correct amount, and standard DML variance estimators can 
remain inadequate when nuisance parameter uncertainty is 
substantial. This analysis also suggests that the choice of $K$ may affect the performance of variance estimation with cross-fitting, though it does not provide clear guidance as to the optimal choice of $K$. We find empirically in the following section that larger values of $K$ tend to perform better, and that smaller values such as $K=2$, which may perform adequately for point estimation, are insufficient for uncertainty quantification. Note that the strategies to variance estimation and inference proposed in Sections \ref{sec: proposed variance estimation method} and \ref{sec: qunatile-based} work with DML estimators, which can help address any remaining under-estimation of uncertainy, as we see in the following section. 

% \textcolor{red}{The results in this section therefore clarify what cross-fitting in DML does and does not capture as a method for handling uncertainty nuisance estimation. In settings where Bayesian nuisance learning is unavailable or }

\section{Simulation studies}
\label{sec: simulations and empirical analysis}

% In this section, we examine the finite-sample performance of proposed methods under several data-generating process (DGP) in two categories of scenarios: the complex nuisance structures and the high-dimensional covariates. 

In this section, we examine the finite-sample performance of the proposed methods under several data-generating processes (DGPs) with complex nuisance structures. We focus primarily on two estimands: the average treatment effect (ATE) and the conditional average treatment effect (CATE). The ATE is defined as $E(Y(1)-Y(0))$, and the CATE is defined as $E(Y(1)-Y(0)\mid \bd{V})$, where $\bd{V}$ is a subset of the covariates $\bd{X}$. For simplicity, we assume that $\bd{V}$ consists of the first $d_v$ covariates of $\bd{X}$. Since $d_v>1$, we evaluate CATE estimators at 100 randomly sampled points from the distribution of $\bd{V}$ rather than presenting the entire estimated CATE surface. We consider a pseudo-outcome regression framework based on the pseudo-outcome introduced in Section \ref{subsec: motiviating example}, which has also been used in \cite{kennedy2023towards,Shin2023Improved,yang2024FWregression}. 

Across all scenarios, we compare four approaches that use the same 
nuisance function estimation methods but differ in point estimation and inference: (i) the proposed approach in Section 
\ref{subsec: conser and asymptotically valid variance estimator} 
without cross-fitting (Normal); (ii) the quantile-based approach in 
Section \ref{subsec: construction of quantile CI} without cross-fitting 
(Quantile); (iii) DML with standard inference (DML); and (iv) DML 
with the proposed variance estimator (Corrected DML). For the DML 
approaches, we vary $K\in\{1,2,5,10\}$, where $K=1$ corresponds to 
using the full sample for both estimation stages without cross-fitting. 
For the ATE and CATE, we use the DML estimators of 
\cite{Chernozhukov2018DML} and \cite{Semenova2021DML_CATE}, 
respectively, adopting DML2 throughout owing to its favorable 
performance \citep{Velez2024DML_folds}. We do not implement the quantile-based approach for $K>1$, as posterior draws of the nuisance parameters across folds are dependent and their joint distribution is difficult to characterize. The proposed variance correction, however, can be easily incorporated into DML. For Corrected DML, we estimate the second-stage variance component using the standard cross-fitted plug-in variance estimator based on the influence function, and the nuisance-induced component using the posterior variance of the estimator without cross-fitting.

% When $K>1$, the proposed quantile-based CI is infeasible as the posterior draws from $\bPsi^{(b)}_k\mid \Dc_{-k}$ are dependent across folds, and accounting for this dependence is intractable. However, the proposed variance estimation method in \ref{subsec: conser and asymptotically valid variance estimator} can still be applied under cross-fitting, which is what we use for Corrected DML. For $\Var_{\Dc_2}(\hat{\Delta})$, we use a plug-in variance estimator based on the influence function, namely, the cross-fitted plug-in asymptotic variance estimator for the second-stage estimation in Algorithm \ref{alg 1}. For $\Var_{\Dc_1}(\hat{\Delta})$, we continue to use the posterior variance of the estimator without cross-fitting for the nuisance-induced component of variability.
%  \[
%     \frac{1}{B-1}\suml{b=1}^B (\Delta(\Dc;\hat{\bPsi}^{(b)})-\Delta(\Dc;\hat{\bPsi}))^2.
% \] 

Across 500 Monte Carlo replications, we assess inferential 
performance using the empirical coverage rate (ECR) of 
95\% confidence intervals, the average confidence interval 
(CI) length, and the ratio of the average estimated standard 
error to the empirical standard deviation (SE ratio). For 
the quantile-based method, we calculate a normal-equivalent 
standard error by dividing the CI length by twice the 97.5th 
percentile of the standard normal distribution. For the ATE 
with $K>1$, we also estimate the cross-fold correlation 
$\rho_K$.

\subsection{Data generating processes and nuisance function estimation}

Throughout, we consider a binary treatment assuming $T\mid\bd{X}=\bd{x}$ follows a Bernoulli distribution with probability $\pi(\bx)$, and $Y\mid T=t,\bd{X}=\bd{x}$ follows a normal distribution with mean $m_t(\bd{x})$ and variance $\sigma_y^2$. Unless otherwise specified, $\sigma_y^2$ is constant. The distribution of $\bd{X}$ varies across settings. We focus mainly on variants of a data-generating process originating in \cite{Gyorfi2002Nonparametric} that has also been analyzed in \citep{kennedy2023towards,yang2024FWregression,Yiu2025PosteriorCorrection}. The original example considers only a relatively simple univariate predictor, which we modify by considering $p=2$ predictors:
\begin{equation}
    \begin{split}
        &X_1,X_2 \overset{i.i.d.}{\sim} U(-1,1), \qquad
        \pi(\bx) = 0.5+0.4\ \text{sign}(x_1)\\
        &m_0(\bx)=m_1(\bx)=\begin{cases}
            (x_1+2)^2/2 & x_1\in[-\infty,-0.5),\\
            x_1/2+0.875 & x_1\in[-0.5,0),\\
            -5(x_1-0.2)^2+1.075 & x_1\in[0,0.5),\\
            x_1+0.125&x_1\in[0.5,\infty],
        \end{cases}
        \label{eq: complex setting 1}
     \end{split}
\end{equation}
where the outcome variance is given by $\sigma_y^2(\bd{x})=0.2-0.1\cos(2\pi x_1)$. 

For the CATE, we consider $d_v=2$. For the second scenario, we increase the difficulty of estimation by setting $p=15$ and letting the covariates follow a multivariate normal distribution with pairwise correlation $0.3$. We retain the treatment assignment mechanism $\pi(\bx)=0.5+0.4\ \text{sign}(x_1)$, while replacing $x_1$ by the standardized aggregate covariate $\frac{1}{\sqrt{p}}\sum_{j=1}^p x_j$ in the outcome regression function $m_0(\bx)=m_1(\bx)$, with the same functional form as in \eqref{eq: complex setting 1}. We set $\sigma_y=1$ and $d_v=5$ for CATE estimation. For the third scenario, we consider the same setting as in Scenario 2, with $m_0(\bx)$ defined as above, but introduce nonlinear treatment effect heterogeneity through $m_1(\bd{x})=m_0(\bd{x})+1+0.5\sin(x_1)+0.2\abs{x_2}-0.1x_4^2$.

% Our second scenario increases the difficulty of estimation by setting $p=15$ and letting the covariates follow a multivariate normal distribution with pairwise correlation $0.3$, though all of $(\pi(\bx), m_0(\bx), m_1(\bx))$ remain unchanged. We assume $\sigma_y=1$, and that $d_v = 5$ for CATE estimation. Lastly, for our third scenario we consider the same setting as scenario 2, except that $m_1(\bd{x})=m_0(\bd{x})+1+0.5\sin(x_1)+0.2\abs{x_2}-0.1x_4^2$ and therefore there exists nonlinear treatment effect heterogeneity.

For nuisance estimation, we fit the outcome models and propensity score model using Bayesian additive regression trees (BART, \cite{Chipman2010BART}), with a probit link for the propensity score model. BART is implemented using the R package \emph{BART} \citep{Sparapani2021BART_R}. For the ATE, second-stage estimation in Algorithm \ref{alg 1} is the sample mean. For the CATE, second-stage estimation is based on a linear model in Scenarios 1 and 2, and a natural cubic spline basis expansion in Scenario 3 to account for nonlinear heterogeneity.

\subsection{Results}

\begin{figure}[!htbp]
    \centering
    \includegraphics[width=0.98\linewidth]{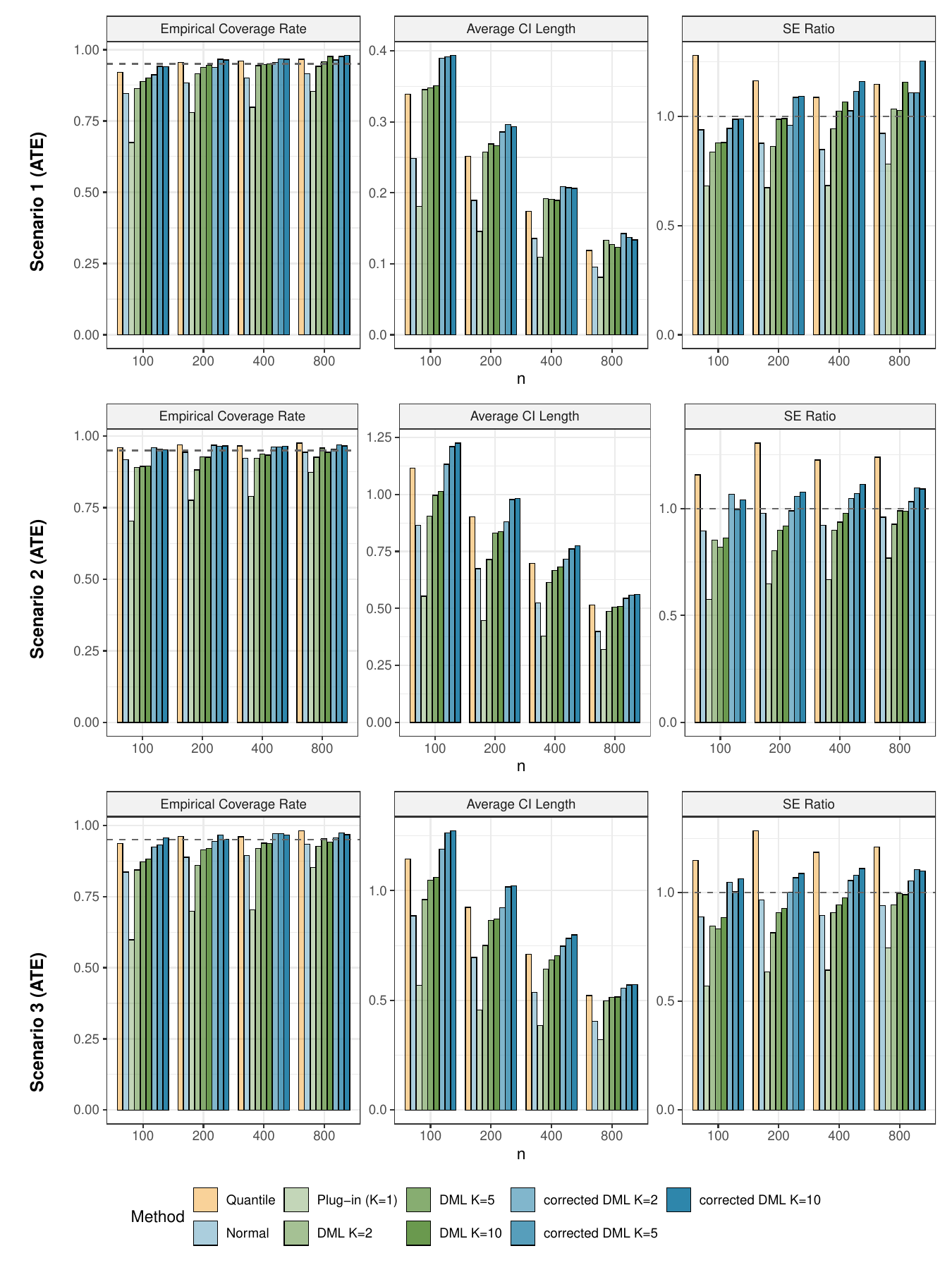}
    \caption{Inferential performance for ATE estimation across three simulation scenarios. Dashed horizontal lines indicate the nominal coverage level ({0.95}) for ECR and the optimal SE ratio ({1.0}). }
    \label{fig: inference plots for ATE}
\end{figure}

We focus on inferential performance for the ATE in Figure 
\ref{fig: inference plots for ATE}, deferring the results for 
point estimation and the CATE to Supplementary Materials Section 4. Generally, using 
the full sample for nuisance function estimation ($K=1$) 
yields the lowest MSE, although it can result in non-negligible 
bias. Across scenarios and estimands, the quantile-based method 
typically yields the largest SE ratio and approximately attains 
the nominal coverage level, with coverage slightly below 95\% 
only in Scenario 3 at the smallest sample size. Despite its 
larger SE ratio, this approach does not necessarily produce 
the longest confidence intervals, as illustrated in the first 
two rows of Figure \ref{fig: inference plots for ATE}. This 
reflects the potentially smaller sampling variability of point 
estimators constructed without cross-fitting. The complex nuisance structures in Scenarios 1-3 can lead to slow nuisance convergence, potentially making normal approximations inaccurate in finite samples. This, together with the bias that can arise without cross-fitting, may explain why the Normal approach does not always attain nominal coverage. Corrected DML combines the bias-reducing properties of cross-fitting with our proposed variance correction, generally yielding coverage closer to the nominal level than standard DML.

In terms of DML estimation and the role of cross-fitting, the simple plug-in variance estimator without cross-fitting substantially underestimates the true variance in general, especially for small sample sizes. The worst SE ratio is 0.62, with an ECR of 74.4\%, in the second row of Figure \ref{fig: inference plots for ATE}. Cross-fitting alleviates this underestimation. Under the same setting, DML with $K=10$ increases the SE ratio to 0.87 and the ECR to 89.0\%. In general, cross-fitting with more folds yields a larger SE ratio and higher ECR. However, cross-fitting does not fully eliminate the problem. For example, in the third row of Figure \ref{fig: inference plots for ATE} when $n=100$, the variance estimator of DML with $K=10$ still significantly underestimates the true variance, with a SE ratio of 0.89 and an ECR of 88.2\%. This finding is consistent with the discussion in Section \ref{sec: DML} that cross-fitting alleviates, but does not fully resolve, variance underestimation. We see that this issue is addressed by incorporating the proposed variance correction as the corrected DML estimator does not have this issue.

Table \ref{table: cross-fold correlations} summarizes the adjusted cross-fold correlations, $(K-1)\rho_K$, which help explain the behavior of the standard DML variance estimator. Larger positive values generally correspond to smaller SE ratios, whereas negative values can lead to overestimation of uncertainty, consistent with the theoretical results in Section \ref{sec: DML}. For example, in Scenario 1 with $n=800$ and $K=10$, $(K-1)\hat{\rho}_K=-0.24$ and the SE ratio is 1.16, indicating overestimation of the true standard deviation. Although the magnitudes of the cross-fold correlations generally decrease with sample size in Scenarios 2 and 3 (though not in Scenario 1), they remain important determinants of inferential performance in finite samples.

Overall, the simulations demonstrate that nuisance parameter uncertainty can materially affect finite-sample inference. Cross-fitting often mitigates, but does not fully resolve, variance underestimation, whereas incorporating the proposed variance correction can substantially improve coverage. The quantile-based approach also exhibits favorable point estimation and inferential performance, despite not employing cross-fitting.

\begin{table}[!htbp]
    \centering
    \setlength{\tabcolsep}{4pt}
    \caption{Adjusted cross-fold correlations, $(K-1)\rho_K$,
    for the ATE in Scenarios 1--3.}
    \label{table: cross-fold correlations}
    \begin{tabular}{r | rrr | rrr | rrr}
        & \multicolumn{3}{c|}{Scenario 1}
        & \multicolumn{3}{c|}{Scenario 2}
        & \multicolumn{3}{c}{Scenario 3} \\
        $n$ & $K=2$ & $K=5$ & $K=10$
            & $K=2$ & $K=5$ & $K=10$
            & $K=2$ & $K=5$ & $K=10$ \\[2pt]
        \hline
        100 & 0.13 & 0.13 & 0.17
            & \textbf{0.31} & 0.24 & 0.22
            & \textbf{0.29} & 0.20 & 0.21 \\
        200 & 0.11 & -0.02 & -0.05
            & 0.30 & 0.09 & 0.10
            & 0.24 & 0.09 & 0.06 \\
        400 & 0.05 & -0.11 & -0.13
            & 0.16 & 0.03 & 0.08
            & 0.10 & 0.03 & 0.06 \\
        800 & -0.16 & -0.07 & \textbf{-0.24}
            & 0.12 & 0.01 & 0.01
            & 0.10 & -0.01 & 0.02 \\
        \hline
    \end{tabular}
\end{table}

\section{Effect of serum folate levels on cholesterol in NHANES}

We analyse data from the National Health and Nutrition Examination Survey (NHANES), maintained by the National Center for Health Statistics of the United States Centers for Disease Control and Prevention. This analysis considers a continuous treatment, illustrating the applicability of the proposed methodology across different estimands and estimators. In Supplementary Materials Section 5, we also examine twelve publicly available datasets with binary treatments and demonstrate that accounting for nuisance parameter uncertainty can materially affect inference. We use the dataset compiled by \cite{patel2016database}, which combines four NHANES survey cycles spanning 1999--2006 and contains a rich collection of demographic characteristics, questionnaire responses, physical examination measurements, and laboratory biomarkers. We examine the effects of serum folate (vitamin B9) levels on LDL and HDL cholesterol. Our dataset consists of $n=1370$ observations with $p=35$ covariates to adjust for potential confounding.

As serum folate is a continuous exposure, our target estimand is the causal exposure--response curve, $E\{Y(t)\}$, for a range of exposure levels $t$. We adopt the doubly robust estimator of \cite{kennedy_ma_mchugh_small_2017}, which constructs the pseudo-outcome
\[
\frac{Y-\mu(X,T)}
{\pi(T\mid X)}
\int \pi(T\mid x)\,d\mathbb{P}(x)
+
\int \mu(x,T)\,d\mathbb{P}(x),
\]
where $\pi(t\mid x)$ denotes the conditional treatment density, $\mu(x,t)=E(Y\mid X=x,T=t)$ is the conditional outcome mean, and $\mathbb{P}$ is the marginal distribution of the covariates. Regressing this pseudo-outcome on the exposure yields an estimator of $E\{Y(t)\}$. In practice, we replace $\mathbb{P}$ with its empirical counterpart $\mathbb{P}_n$. We estimate $\mu(x,t)$ and $E(T\mid X=x)$ using BART, assuming a homoskedastic normal conditional distribution for the treatment to estimate its density. For second-stage estimation, we regress the pseudo-outcomes on a natural cubic spline basis expansion of the exposure using least squares.

\begin{figure}[!htbp]
    \centering
    \includegraphics[width=0.95\linewidth]{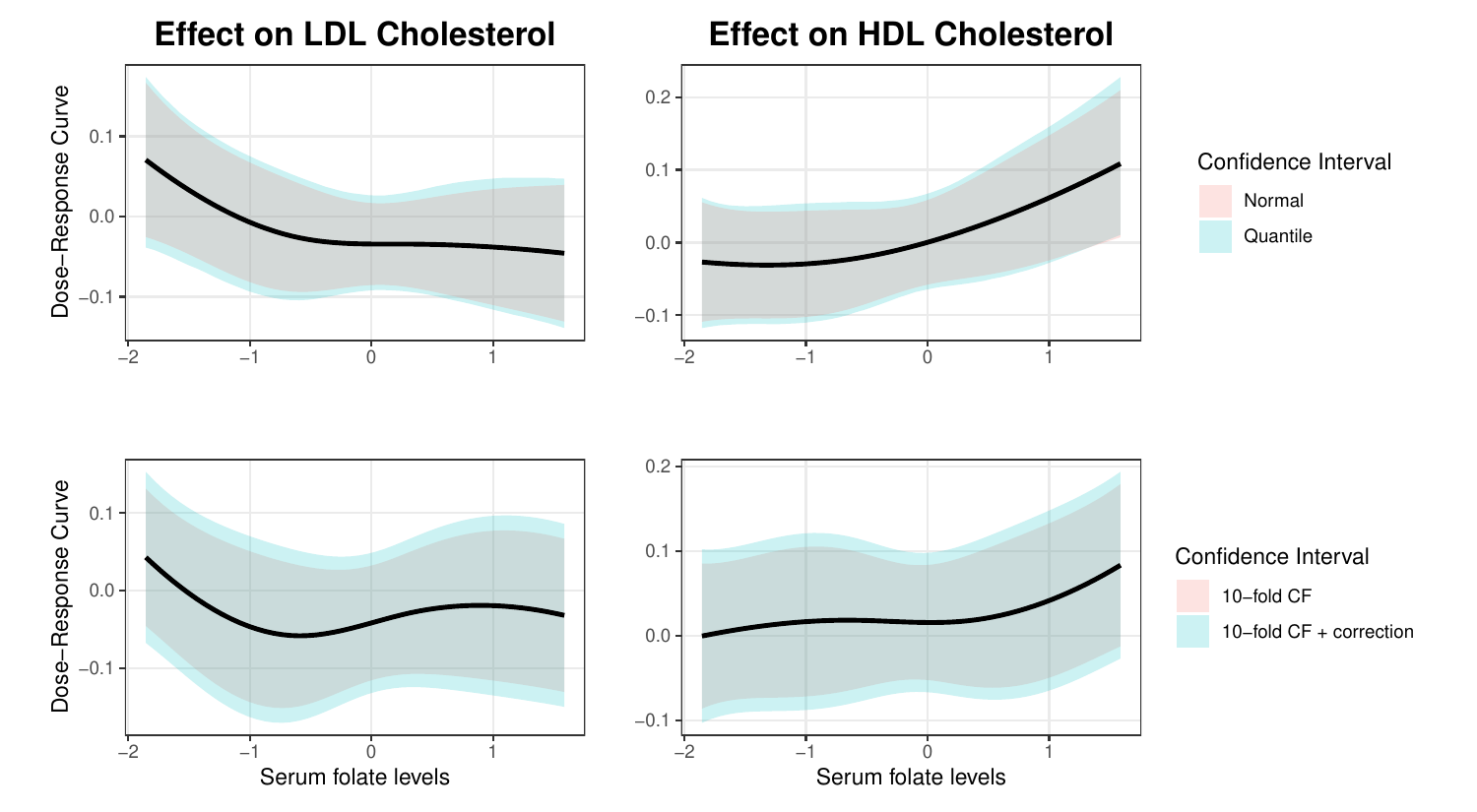}
    \caption{Exposure-response curve for the effect of serum folate levels on LDL and HDL cholesterol. The top panel corresponds to the Quantile and Normal approaches that do not use cross-fitting, while the bottom panel corresponds to estimators that incorporate 10-fold cross-fitting. }
    \label{fig:NHANEScontinuous}
\end{figure}

Figure \ref{fig:NHANEScontinuous} displays the estimated exposure--response curves over the 5th to 95th percentiles of the observed exposure distribution. The estimated curves suggest that higher serum folate levels are associated with lower LDL cholesterol and higher HDL cholesterol, consistent with previous findings \citep{feng2023associations}. Interestingly, the estimated reduction in LDL cholesterol occurs primarily at lower exposure levels, whereas the estimated increase in HDL cholesterol is more pronounced at higher exposure levels. However, there is a moderate degree of uncertainty around these estimates, limiting the strength of the conclusions that can be drawn.

% In terms of the proposed approach to inference, we can examine the relative contributions of the two terms in the variance estimator proposed in Section \ref{subsec: conser and asymptotically valid variance estimator}. The first term accounts for the uncertainty in the estimator ignoring parameter uncertainty, while the second term accounts for parameter uncertainty, which is typically negligible asymptotically, but can play a role in finite samples. The amount of parameter uncertainty varies across the exposure-response curve, but on average across the curve, the variance term stemming from parameter uncertainty accounts for 36\% of the total estimated variance. We can also compare the width of the intervals from 10-fold cross-fitting both with and without the correction for parameter uncertainty. As we have seen, cross-fitting partially accounts for parameter uncertainty, but in this case, the correction still widens the interval by 19\% on average across the exposure-response curve. These results suggest that parameter uncertainty plays a significant role in this analysis, and ignoring such uncertainty would lead to quite different confidence bands. This could be due to the fact that conditional density functions are generally harder to estimate than propensity scores for binary treatments, and the uncertainty in these estimates contributes significantly to overall variability in the estimator. 

We can also examine the relative contributions of the two components of the variance estimator proposed in Section \ref{subsec: conser and asymptotically valid variance estimator}. Although the contribution of nuisance parameter uncertainty varies across the exposure--response curves, it accounts for 36\% of the total estimated variance on average. Even with 10-fold cross-fitting, incorporating the proposed variance correction increases confidence interval widths by 19\% on average across the curve. These findings demonstrate that nuisance parameter uncertainty remains substantial in this application, even when cross-fitting is employed. One possible explanation is the additional difficulty of estimating 
conditional treatment densities for continuous exposures, relative to propensity scores for binary treatments.

\section{Discussion}
\label{sec: discussion}
This paper studies uncertainty quantification and inference for two-stage estimators with estimated nuisance parameters, with particular attention to settings in which nuisance estimators converge slowly or exhibit substantial finite-sample variability. We propose a variance estimator and inferential strategy for a broad class of smooth semiparametric functionals that explicitly accounts for nuisance parameter uncertainty, and we show that it is conservative in finite samples and consistent in the sense that its bias is asymptotically negligible relative to the true variance of the estimator. We further develop an alternative inference strategy that does not rely on a known asymptotic distribution for the target estimator. For settings in which the sampling distribution of nuisance estimators is unknown, we provide novel theoretical results showing that cross-fitting partially, but not fully, accounts for nuisance-induced variability and may lead to over- or under-estimation of uncertainty. Through theoretical analysis and simulations, our results demonstrate that nuisance parameter uncertainty can substantially affect inference and should not always be ignored.

Several directions remain for future research. First, it would be valuable to extend the proposed variance estimation and inferential strategy to settings with non-Bayesian nuisance estimation, where the sampling distribution of the parameters of the nuisance functions is not directly available and is generally more difficult to characterize. While this will not be generally feasible in situations where nuisance parameter uncertainty is unavailable, approximate approaches may be developed to extend our inferential procedure to a broader class of nuisance function estimates.

% \section{Placeholder}

%%%%%%%%%%%%%%%%%%%%%%%%%%%%%%%%%%%%%%%%%%%%%%
%% Single Appendix:                         %%
%%%%%%%%%%%%%%%%%%%%%%%%%%%%%%%%%%%%%%%%%%%%%%
%\begin{appendix}
%\section*{???}%% if no title is needed, leave empty \section*{}.
%\end{appendix}
%%%%%%%%%%%%%%%%%%%%%%%%%%%%%%%%%%%%%%%%%%%%%%
%% Multiple Appendixes:                     %%
%%%%%%%%%%%%%%%%%%%%%%%%%%%%%%%%%%%%%%%%%%%%%%
\begin{appendix}

\newtheorem{corollary}{Corollary}
\newtheorem{condition}{Condition}
\newcommand{\Ns}{\mathbb{N}}

\section{Validity of quantile-based intervals under second oracle efficiency}

\setcounter{assumption}{7}

In Section \ref{sec: qunatile-based} we developed theory for the quantile-based intervals under first oracle efficiency, but now we extend those results to the situation with second oracle efficiency. First, we detail analogous assumptions that are needed for valid inference under second oracle efficiency. 
\begin{assumption}[Asymptotically Valid Stage 1 Inference]
    There exists a non-degenerate, continuous limiting distribution $\Tilde{F}$ and a sequence $\Tilde{\delta}_n\to\infty$ such that for any $t\in\Rs$,
    \[
    \Pi\left(\Tilde{\delta}_n\left(\Delta(P^\ast;\bPsi)-\Delta(P^\ast;\bPsi^\ast)\right)\leq t\mid\Dc_1\right)\overset{P^\ast}{\to}\Tilde{F}(t),
    \]
    where $\Pi(\cdot\mid\Dc_1)$ denotes the posterior distribution of $\bPsi$.
    \label{assump: asymptotica valid stage 1 inference}
\end{assumption}

Assumption \ref{assump: asymptotica valid stage 1 inference} specifies the asymptotic behavior of the posterior distribution of the oracle functional $\Delta(P^\ast;\bPsi)$ when the data-generating distribution $P^\ast$ is treated as known. The assumption requires that posterior uncertainty in $\Delta(P^\ast;\bPsi)$ concentrates around its true value $\Delta(P^\ast;\bPsi^\ast)$ at rate $\Tilde{\delta}_n^{-1}$, with a non-degenerate continuous limiting distribution $\Tilde{F}$. This condition ensures that posterior quantiles yield asymptotically valid credible intervals for the oracle estimator under the true data-generating process. 

Additionally, we need an assumption showing that the variability of second stage estimation is negligible in comparison to posterior variability in this regime.
 
\begin{assumption}
    Let $\bPsi\sim \Pi(\cdot\mid\Dc_1)$.
    There exist a sequence $\Tilde{\lambda}_n=o(\Tilde{\delta}_n^{-1})$ and a constant $\Tilde{C}>0$ such that 
    \[
    P^\dagger(\abs*{\Delta(\Dc_2^{(m)};\bPsi)-\Delta(P^\ast;\bPsi)}\leq \Tilde{C}\Tilde{\lambda}_n)\overset{P^\ast}{\to}1.
    \]
    \label{assump: uniform upper bounds for stage 2}
\end{assumption}
Assumption \ref{assump: uniform upper bounds for stage 2} controls the discrepancy between the second-stage estimator evaluated at the empirical distribution of the data and its oracle counterpart evaluated at the population distribution $P^\ast$. Under the conditional joint law $P^\dagger$, the assumption requires this discrepancy to be asymptotically negligible relative to the rate $\Tilde{\delta}_n^{-1}$. In particular, it guarantees that the empirical quantiles of $\{\Delta(\Dc_2^{(m)};\bPsi^{b})\}$ are asymptotically equivalent to those of the oracle posterior distribution of $\{\Delta(P^\ast;\bPsi)\}$. Such bounds are typically implied by smoothness of the functional $\Delta(\cdot;\bPsi)$ and standard concentration properties of the empirical distribution $\Pb_{n_2}$. Under the preceding conditions, the proposed quantile-based confidence interval remains asymptotically valid in the second oracle efficiency regime.
\setcounter{theorem}{3}
\begin{theorem}
    \label{thm: asymp validity of quantile-based 2}Suppose that Assumptions \ref{assump: asymptotica valid stage 1 inference} and \ref{assump: uniform upper bounds for stage 2} hold. Then the quantile-based confidence interval $CI_\alpha(\Hat{\Delta})$ attains $1-\alpha$ frequentist coverage for $\tau^\ast$, i.e., $P^\ast(\tau^\ast\in CI_\alpha(\Hat{\Delta}))\to1-\alpha$.
\end{theorem}
This result shows that valid inference is possible under second oracle efficiency, which includes situations with slow rates of contraction for the nuisance functions, but there are certain caveats to this result worth emphasizing. Assumption \ref{assump: asymptotica valid stage 1 inference} implicitly assumes that the bias of the estimator is asymptotically negligible compared to its variability. This is a difficult assumption to verify in settings where nuisance functions contract slowly. Controlling this bias would likely require the use of higher order influence functions, which is beyond the scope of this article. We view our procedure as having the potential to provide valid inference in such difficult settings, but at the very least provides more conservative inference than analogous approaches that ignore parameter uncertainty.

\section{Proofs}
\subsection{Proof of conservativeness\label{appendix: conservativeness}}
\begin{proof}
    First, we show that 
    \begin{equation}
    E\left(\Var_{\Dc_2}\left(\hat{\Delta}\right) + \Var_{\Dc_1}\left(\hat{\Delta}\right)\right) \geq V^\ast.
    \label{eq: conservative equation}
   \end{equation}

    By the law of total variance, (\ref{eq: conservative equation}) is equivalent to showing that
\begin{equation*}
    \begin{split}
        E_{\Dc_1}\left( \Var_{\Dc_2}(\hat{\Delta})\right) + E_{\Dc_2}\left( \Var_{\Dc_1}(\hat{\Delta})\right) &\geq E_{\Dc_1}\left( \Var_{\Dc_2}(\hat{\Delta})\right) + \Var_{\Dc_1}\left( E_{\Dc_2}(\hat{\Delta})\right)\\
         E_{\Dc_2}\left( \Var_{\Dc_1}(\hat{\Delta})\right) &\geq \Var_{\Dc_1}\left( E_{\Dc_2}(\hat{\Delta})\right).
    \end{split}
\end{equation*}

Since 
$\Var_{\Dc_1}(\hat{\Delta}) = E_{\Dc_1}\left(\hat{\Delta}-E_{\Dc_1}(\hat{\Delta})\right)^2$ and $\Var_{\Dc_1}\left( E_{\Dc_2}(\hat{\Delta})\right) = E_{\Dc_1}\left( E_{\Dc_2}(\hat{\Delta})-E_{\Dc_1}E_{\Dc_2}(\hat{\Delta})\right)^2$, then it is also equivalent to showing 

\begin{equation*}
    \begin{split}
        E_{\Dc_2}\left( E_{\Dc_1}\left(\hat{\Delta}-E_{\Dc_1}(\hat{\Delta})\right)^2\right) &\geq E_{\Dc_1}\left( E_{\Dc_2}(\hat{\Delta})-E_{\Dc_1}E_{\Dc_2}(\hat{\Delta})\right)^2\\
        E_{\Dc_1}\left( E_{\Dc_2}\left(\hat{\Delta}-E_{\Dc_1}(\hat{\Delta})\right)^2\right)&\geq E_{\Dc_1}\left( E_{\Dc_2}(\hat{\Delta})-E_{\Dc_1}E_{\Dc_2}(\hat{\Delta})\right)^2
    \end{split}
\end{equation*}

Finally, it suffices to show that 
\[
E_{\Dc_2}\left(\hat{\Delta}-E_{\Dc_1}(\hat{\Delta})\right)^2 - \left( E_{\Dc_2}(\hat{\Delta})-E_{\Dc_1}E_{\Dc_2}(\hat{\Delta})\right)^2 \geq0
\]

Since $E_{\Dc_2} \left((\hat{\Delta}-E_{\Dc_1}(\hat{\Delta}))*1\right)=E_{\Dc_2}(\hat{\Delta})-E_{\Dc_1}E_{\Dc_2}(\hat{\Delta})$, by the Cauchy--Schwarz inequality, the above inequality holds, and thus (\ref{eq: conservative equation}) holds.

Second, we show that
\[
E_{\Dc}(V^\dagger) 
        \leq V^\ast + \min\left( E_{\Dc_1}\left( \Var_{D_2}(\hat{\Delta})\right), E_{\Dc_2}\left( \Var_{\Dc_1}(\hat{\Delta})\right)\right).
\]

Without loss of generality, we assume that $E_{\Dc_1}\left( \Var_{D_2}(\hat{\Delta})\right)\geq E_{\Dc_2}\left( \Var_{\Dc_1}(\hat{\Delta})\right)$; otherwise we swap $\Dc_1$ and $\Dc_2$. Since $E_{\Dc_1}\left( \Var_{D_2}(\hat{\Delta})\right) + \Var_{D_2}\left( E_{\Dc_1}(\hat{\Delta})\right)=V^\ast$, it is equivalent to show that
\[
E_{\Dc_2}\left( \Var_{\Dc_1}(\hat{\Delta})\right)\leq \Var_{D_2}\left( E_{\Dc_1}(\hat{\Delta})\right)+E_{\Dc_2}\left( \Var_{\Dc_1}(\hat{\Delta})\right),
\]
which holds trivially.
\end{proof}

\subsection{Proof of Theorem \ref{thm: asymp validity of variance etimator 1}}

First, we show a straightforward lemma, which will be required in the subsequent proof. 

\begin{lemma}
   Let $\{U_n:n\in\Ns\}$ and $\{W_n:n\in\Ns\}$ be sequences of random variables. Suppose that $U_n$ is uniformly integrable and $U_n=o_p(1)$. Then 
    \[
    E[U_n\mid W_n]=o_p(1).
    \]

    \label{lemma: uniform integrability}
\end{lemma}
\begin{proof}
Since $U_n=o_p(1)$ and $\{U_n\}$ is uniformly integrable, Vitali's theorem implies
\[
\lim_{n\to\infty}E[\abs{U_n}]=0.
\]

For any $\delta>0$, by Markov's inequality,
    \[
    P(\abs{E[U_n\mid W_n]}>\delta)\leq \dfrac{E\abs{E[\abs{U_n}\mid W_n]}}{\delta}=\dfrac{E\abs{U_n}}{\delta}.
    \]

Thus $P(|E[U_n\mid W_n]|>\delta)\to0$, i.e., $E[U_n\mid W_n]=o_p(1)$.
\end{proof}

\begin{proof}
The proof proceeds in two steps:
\begin{longlist}
    \item We show that $\Var_{\Dc_1}(\hat{\Delta}) =o_p(V^*)$.
    \item We show that $\Var_{\Dc_2}(\hat{\Delta})-V^\ast=o_p(V^*)$.
\end{longlist}

We begin using Assumptions \ref{assump: oracle efficient} and \ref{assump: negligible bias} to show that $\Hat{\Delta}-\check{\Delta}=o_p(\sqrt{V^*})$. To show this result, it suffices to show that $\dfrac{\check{R}^2}{V^*}=1+o(1)$. By assumption, $\dfrac{(\Hat{\Delta}-\check{\Delta})^2}{\check{R}^2}$ is uniformly integrable. It then follows that $\dfrac{\Hat{\Delta}-\check{\Delta}}{\check{R}}$ is uniformly integrable. Moreover, since $\dfrac{\Hat{\Delta}-\check{\Delta}}{\check{R}}=o_p(1)$ and $\dfrac{\Hat{\Delta}-\check{\Delta}}{\check{R}}$ is uniformly integrable,  Lemma \ref{lemma: uniform integrability} implies $E_{\Dc_1}\bigg[\dfrac{\Hat{\Delta}-\check{\Delta}}{\check{R}} \bigg] = E \bigg[\dfrac{\Hat{\Delta}-\check{\Delta}}{\check{R}}\mid \Dc_2 \bigg]=o_p(1)$.

Since 
\[
\begin{split}
    \abs*{E_{\Dc}[(\hat{\Delta}-\tau^\ast)^2]-E_{\Dc}(\check{\Delta}-\tau^\ast)^2}
    &= \abs*{E_{\Dc}(\hat{\Delta}-\check{\Delta})^2 + 2E_{\Dc}[(\hat{\Delta}-\check{\Delta})(\check{\Delta}-\tau^\ast)]}  \\
    &\leq \abs*{E_{\Dc}(\hat{\Delta}-\check{\Delta})^2} +\abs*{ 2E_{\Dc}[(\hat{\Delta}-\check{\Delta})(\check{\Delta}-\tau^\ast)]} \\
    &\leq \abs*{E_{\Dc}(\hat{\Delta}-\check{\Delta})^2} + 2 \sqrt{E_{\Dc}(\hat{\Delta}-\check{\Delta})^2E_{\Dc}(\check{\Delta}-\tau^\ast)^2}\\
    &=o(\check{R}^2),
\end{split}
\] and \[
\begin{split}
    E_{\Dc}[(\hat{\Delta}-\tau^\ast)^2]&=\Var_{\Dc}(\hat{\Delta})+\left(E(\hat{\Delta})-\tau^\ast\right)^2\\
    &=V^*+o(V^*),
\end{split}
\]
we have $\dfrac{\check{R}^2}{V^*}= 1 + o(1)$. Note that $\check{R}^2=E_{\Dc}(\check{\Delta}-\tau^\ast)^2$. Therefore, Assumption \ref{assump: oracle efficient} is equivalent to $\hat{\Delta}-\check{\Delta}=o_p(V^*)$.

Now we will aim to show that $\Var_{\Dc_1}(\hat{\Delta})=o_p(V^*)$. Since $\check{\Delta}=\Delta(\Dc_2;\bPsi^\ast)$ only depends on $\Dc_2$, we have \[
\begin{split}
    \Var_{\Dc_1}(\hat{\Delta}) 
    &=\Var_{\Dc_1}(\hat{\Delta}-\check{\Delta})\\
    &\leq E_{\Dc_1}(\hat{\Delta}-\check{\Delta})^2\\
    &=o_p(V^*),
\end{split}
\]
where \[
E_{\Dc_1}\bigg[\dfrac{(\hat{\Delta}-\check{\Delta})^2}{V^*} \bigg]=E \bigg[\dfrac{(\hat{\Delta}-\check{\Delta})^2}{V^*}\mid\Dc_2 \bigg]=o_p(1)
\] by Lemma \ref{lemma: uniform integrability}.

\noindent\textbf{Step 2: $\Var_{\Dc_2}(\hat{\Delta})-V^*=o_p(V^*)$.}
Since $V^\dagger =\Var_{\Dc_1}(\hat{\Delta}) + \Var_{\Dc_2}(\hat{\Delta})$, it remains to show that $\Var_{\Dc_2}(\hat{\Delta})-V^*=o_p(V^*)$. We first establish that $\Var_{\Dc_2}(\check{\Delta})=O(V^*)$:

\begin{equation*}
    \begin{split}
        \Var_{\Dc_2}(\check{\Delta})&=E_{\Dc_1}\Var_{\Dc_2}(\check{\Delta})\\
        &=E_{\Dc_1}\Var_{\Dc_2}(\check{\Delta}-\hat{\Delta} + \hat{\Delta})\\
        &\leq 2 E_{\Dc_1}\left( \Var_{\Dc_2}(\check{\Delta}-\hat{\Delta}) +  \Var_{\Dc_2}(\hat{\Delta})\right)\\
        &\leq 2 \Var_{\Dc}(\check{\Delta}-\hat{\Delta}) + 2E_{\Dc_1}\Var_{\Dc_2}(\hat{\Delta})\\
        &\leq 2 E_{\Dc}(\check{\Delta}-\hat{\Delta})^2 + 2E_{\Dc_1}\Var_{\Dc_2}(\hat{\Delta})\\
        &=2o(V^*) + 2E_{\Dc_1}\Var_{\Dc_2}(\hat{\Delta})\\
        &\leq 2o(V^*) + 2 V^*.
    \end{split}
\end{equation*}

Next, 
\[
\begin{split}
    \abs*{\Var_{\Dc_2}(\hat{\Delta})-\Var_{\Dc_2}(\check{\Delta})} &= \abs*{\Var_{\Dc_2}(\hat{\Delta}-\check{\Delta} + \check{\Delta})-\Var_{\Dc_2}(\check{\Delta})} \\
    &=\abs*{\Var_{\Dc_2}(\hat{\Delta}-\check{\Delta}) + 2\Cov_{\Dc_2}(\hat{\Delta}-\check{\Delta},\check{\Delta})}\\
    &\leq \Var_{\Dc_2}(\hat{\Delta}-\check{\Delta}) + 2\sqrt{\Var_{\Dc_2}(\hat{\Delta}-\check{\Delta})\Var_{\Dc_2}(\check{\Delta})}\\
    &=o_p(V^*)+o_p(\sqrt{\Var_{\Dc_2}(\check{\Delta})V^*}) \\
    & = o_p(V^*),
\end{split}
\]
where $\Var_{\Dc_2}(\hat{\Delta}-\check{\Delta})=o_p(V^*)$ again follows from Lemma \ref{lemma: uniform integrability}.

Finally, note that 

\[
\begin{split}
    V^*=\Var_{\Dc}(\hat{\Delta}) &= \Var_{\Dc}(\hat{\Delta}-\check{\Delta} + \check{\Delta})\\
    &=\Var_{\Dc}(\hat{\Delta}-\check{\Delta}) + 2\Cov_{\Dc}(\hat{\Delta}-\check{\Delta},\check{\Delta})+\Var_{\Dc}(\check{\Delta})\\
    &=o(V^*)+o(\sqrt{\Var_{\Dc}(\check{\Delta})V^*})+\Var_{\Dc}(\check{\Delta}) \\
    & = o(V^*) + \Var_{\Dc}(\check{\Delta}),
\end{split}
\]
where $\Var_{\Dc}(\check{\Delta})=\Var_{\Dc_2}(\check{\Delta})$. This completes the proof.
\end{proof}

\subsection{Proof of Theorem \ref{thm: asymp validity of variance etimator 2}}

\begin{proof}
    The proof follows the same argument as that of Theorem \ref{thm: asymp validity of variance etimator 1}, with $\check{\Delta}$ replaced by $\Tilde{\Delta}$ throughout; all intermediate bounds and rate arguments remain unchanged.
\end{proof}
\subsection{Proof of Theorem \ref{thm: asymp validity of quantile-based}}

\begin{proof}

    First, we show that for any $t\in\Rs$,
    \[
    P^\dagger\left(\delta_n\left(\Delta(\Dc_2^{(m)};\bPsi)-\Delta(\Dc_2;\bPsi^\ast)\right)\leq t\right)\overset{P^\ast}{\to} F(t).
    \]

    Define 
    \[
    \begin{split}
        &A_n(t)=\{\delta_n\left(\Delta(\Dc_2^{(m)};\bPsi)-\Delta(\Dc_2;\bPsi^\ast)\right)\leq t\},\\
        & B_n=\{\abs{\Delta({\Dc_2^{(m)};\bPsi)-\Delta(\Dc_2^{(m)};\bPsi^\ast)}\leq C\lambda_n)}\},
    \end{split}
    \]
    and \[
    E_n(t)=\{\delta_n(\Delta(\Dc_2^{(m)};\bPsi^\ast)-\Delta(\Dc_2;\bPsi^\ast))\leq t\}.
    \] 
    
    Then
    \[
    \begin{split}
        P^\dagger\left(A_n(t)\right)&=P^\dagger\left(A_n(t)\cap B_n\right) +  P^\dagger\left(A_n(t)\cap B_n^c\right).\\
    \end{split}
    \]

    On the event $B_n$, we have 
    \[
    E_n(t-C\lambda_n\delta_n)\subset A_n(t)\cap B_n \subset E_n(t+C\lambda_n\delta_n),
    \]
    which implies  \[
    P^\dagger\left(E_n(t-C\lambda_n\delta_n)\right)\leq P^\dagger\left(A_n(t)\cap B_n\right)\leq P^\dagger\left(E_n(t+C\lambda_n\delta_n)\right),
    \] i.e.
    \[
    \Pb_{n_2}\left(E_n(t-C\lambda_n\delta_n)\right)\leq P^\dagger\left(A_n(t)\cap B_n\right)\leq \Pb_{n_2}\left(E_n(t+C\lambda_n\delta_n)\right).
    \]
    
    Since $\lambda_n\delta_n\to0$ by Assumption \ref{assump: uniform upper bounds for stage 1}, it follows that
    \[
    P^\dagger\left(A_n(t)\cap B_n\right)\overset{P^\ast}{\to} F(t).
    \]

    Moreover, \[
    P^\dagger\left(A_n(t)\cap B_n^c\right)\leq P^\dagger(B_n^c)
    \] and since $P^\dagger\left(B_n^c\right)\overset{P^\ast}{\to}0$ by Assumption \ref{assump: uniform upper bounds for stage 1}, it follows that $P^\dagger\left(A_n(t)\cap B_n^c\right)\to 0$.

    Combining the two parts yields
    \[
    P^\dagger(A_n(t))\overset{P^\ast}{\to}F(t).
    \]

    Second, since $F$ is continuous and non-degenerating, standard arguments imply quantile consistency. In particular,
    \[
    P^\ast(\tau^\ast\in CI_\alpha(\Hat{\Delta}))\to 1 - \alpha.
    \]

    Note that, conditional on the realized data $\Dc$, if we first draw $\bPsi$ from $\Pi(\cdot\mid\Dc_1)$ and then resampled $\Dc_2^{(m)}$ from $\Pb_{n_2}$, the joint distribution of $(\Dc_2^{(m)}, \bPsi)$ is $P^\dagger$. The Monte Carlo draws \[\delta_n\left(\Delta(\Dc_2^{(m)};\bPsi)\right)
    \]
    therefore have the distribution induced by $P^\dagger$, and the confidence interval $CI_\alpha(\Hat{\Delta})$ is constructed from the corresponding empirical quantiles. The asymptotic coverage then follows from the convergence established above.
\end{proof}

\subsection{Proof of Theorem \ref{thm: asymp validity of quantile-based 2}}
\begin{proof}

    First, we show that for any $t\in\Rs$,
    \[
    P^\dagger\left(\Tilde{\delta}_n\left(\Delta(\Dc_2^{(m)};\bPsi)-\Delta(\Dc_2;\bPsi^\ast)\right)\leq t\right)\overset{P^\ast}{\to} \Tilde{F}(t).
    \]

    Define 
    \[
    \begin{split}
        &A'_n(t)=\{\Tilde{\delta}_n\left(\Delta(\Dc_2^{(m)};\bPsi)-\Delta(\Dc_2;\bPsi^\ast)\right)\leq t\},\\
        &B'_n =\{\abs*{\Delta(\Dc_2^{(m)};\bPsi)-\Delta(P^\ast;\bPsi)}\leq \Tilde{C}\Tilde{\lambda}_n)\},
    \end{split}
    \] and 
    \[
    E'_n(t)=\{\Tilde{\delta}_n\left(\Delta(P^\ast;\bPsi)-\Delta(P^\ast;\bPsi^\ast)\right)\leq t\}.
    \]

        Then
    \[
    \begin{split}
        P^\dagger\left(A'_n(t)\right)&=P^\dagger\left(A'_n(t)\cap B'_n\right) +  P^\dagger\left(A'_n(t)\cap (B'_n)^{c}\right).\\
    \end{split}
    \]

    On the event $B'_n$, we have 
    \[
    E'_n(t-\Tilde{C}\Tilde{\lambda}_n\Tilde{\delta}_n)\subset A'_n(t)\cap B'_n \subset E'_n(t+\Tilde{C}\Tilde{\lambda}_n\Tilde{\delta}_n),
    \]
    which implies  \[
    P^\dagger\left(E'_n(t-\Tilde{C}\Tilde{\lambda}_n\Tilde{\delta}_n)\right)\leq P^\dagger\left(A'_n(t)\cap B'_n\right)\leq P^\dagger\left(E'_n(t+\Tilde{C}\Tilde{\lambda}_n\Tilde{\delta}_n)\right),
    \] i.e.
    \[
    \Pi\left(E'_n(t-\Tilde{C}\Tilde{\lambda}_n\Tilde{\delta}_n\mid \Dc_1)\right)\leq P^\dagger\left(A'_n(t)\cap B'_n\right)\leq \Pi\left(E'_n(t+\Tilde{C}\Tilde{\lambda}_n\Tilde{\delta}_n\mid \Dc_1)\right).
    \]
    
    Since $\Tilde{\lambda}_n\Tilde{\delta}_n\to0$ by Assumption \ref{assump: uniform upper bounds for stage 2}, Assumption \ref{assump: asymptotica valid stage 1 inference} implies that
    \[
    P^\dagger\left(A'_n(t)\cap B'_n\right)\overset{P^\ast}{\to} \Tilde{F}(t).
    \]

    Moreover, \[
    P^\dagger\left(A'_n(t)\cap (B'_n)^{c}\right)\leq P^\dagger((B'_n)^{c})
    \] and since $P^\dagger\left((B'_n)^{c}\right)\overset{P^\ast}{\to}0$ by Assumption \ref{assump: uniform upper bounds for stage 2}, it follows that $P^\dagger\left(A'_n(t)\cap (B'_n)^{c})\right)\to 0$.

    Combining the two parts yields
    \[
    P^\dagger(A'_n(t))\overset{P^\ast}{\to}\Tilde{F}(t).
    \]

    Second, since $\Tilde{F}$ is continuous and non-degenerating, standard arguments imply quantile consistency. In particular,
    \[
    P^\ast(\tau^\ast\in CI_\alpha(\Hat{\Delta}))\to 1 - \alpha.
    \]
    
    Note that, conditional on the realized data $\Dc$, if we first draw $\bPsi$ from $\Pi(\cdot\mid\Dc_1)$ and then resampled $\Dc_2^{(m)}$ from $\Pb_{n_2}$, the joint distribution of $(\Dc_2^{(m)}, \bPsi)$ is $P^\dagger$. The Monte Carlo draws \[\Tilde{\delta}_n\left(\Delta(\Dc_2^{(m)};\bPsi)\right)
    \]
    therefore have the distribution induced by $P^\dagger$, and the confidence interval $CI_\alpha(\Hat{\Delta})$ is constructed from the corresponding empirical quantiles. The asymptotic coverage then follows from the convergence established above.
    
\end{proof}

\section{Technical Details for Section \ref{sec: DML} }
Denote  $E[Z_i(\hat{\bPsi}_k)]=\tilde{\tau}$, for all $k$ and $i\in I_k$.
\[
\begin{split}
    \hat{\sigma}^2_{cf}&=\dfrac{1}{n-1}\suml{k=1}^K\suml{i\in I_k}(Z_i(\hat{\bPsi}_k)-\hat{\tau}_{dml})^2\\
    &=\dfrac{1}{n-1}\suml{k=1}^K\left(\suml{i\in I_k}\left(Z_i(\hat{\bPsi}_k)-\hat{\tau}_{k,dml}+\hat{\tau}_{k,dml}-\hat{\tau}_{dml}\right)^2\right)\\
    &=\dfrac{1}{n-1}\suml{k=1}^K\left(\suml{i\in I_k}\left(Z_i(\hat{\bPsi}_k)-\hat{\tau}_{k,dml}\right)^2+\left(\hat{\tau}_{k,dml}-\hat{\tau}_{dml}\right)^2\right)\\
    &=\dfrac{n-K}{n-1}\dfrac{1}{n-K}\suml{k=1}^K\suml{i\in I_k}\left(Z_i(\hat{\bPsi}_k)-\hat{\tau}_{k,dml}\right)^2+\\
    &\qquad\dfrac{K-1}{n-1}\dfrac{1}{K-1}\suml{k=1}^Kn_g\left(\hat{\tau}_{k,dml}-\hat{\tau}_{dml}\right)^2.
\end{split}
\]

Let \[
\hat{\sigma}_w^2=\dfrac{1}{n-K}\suml{k=1}^K\suml{i\in I_k}\left(Z_i(\hat{\bPsi}_k)-\hat{\tau}_{k,dml}\right)^2,
\] and 
\[
\hat{\sigma}^2_b=\dfrac{1}{K-1}\suml{k=1}^Kn_g\left(\hat{\tau}_{k,dml}-\hat{\tau}_{dml}\right)^2.
\]
Then, $\hat{\sigma}^2_{cf}=\dfrac{n-K}{n-1}\hat{\sigma}_w^2+\dfrac{K-1}{n-1}\hat{\sigma}^2_b$.

For the expected within-fold variance, by law of total variance,
\[
\begin{split}
    E\hat{\sigma}_w^2&=\dfrac{1}{n-K}\suml{k=1}^K\suml{i\in I_k}E\left(Z_i(\hat{\bPsi}_k)-\hat{\tau}_{k,dml}\right)^2\\
    &=\dfrac{1}{n-K}\suml{k=1}^K\suml{i\in I_k}\left(E\Var(Z_i(\hat{\bPsi}_k)-\hat{\tau}_{k,dml}\mid \hat{\bPsi}_k)+\Var E (Z_i(\hat{\bPsi}_k)-\hat{\tau}_{k,dml}\mid \hat{\bPsi}_k)\right)\\
    &=\dfrac{1}{n-K}\suml{k=1}^K(n_g-1) E\Var(Z_i(\hat{\bPsi}_k)\mid\hat{\bPsi}_k)\\
    &=E\Var(Z_i(\hat{\bPsi}_k)\mid\hat{\bPsi}_k).
\end{split}
\]

For the expected between-fold variance,
\[
\begin{split}
    E\hat{\sigma}^2_b&=E\dfrac{1}{K-1}\suml{k=1}^Kn_g\left(\hat{\tau}_{k,dml}-\tilde{\tau}+\tilde{\tau}-\hat{\tau}_{dml}\right)^2\\
    &=E\dfrac{1}{K-1}\suml{k=1}^Kn_g\left(\left(\hat{\tau}_{k,dml}-\tilde{\tau}\right)^2-\left(\tilde{\tau}-\hat{\tau}_{dml}\right)^2\right)\\
    &=\dfrac{1}{K-1}n_g\suml{k=1}^K\left(\Var(\hat{\tau}_{k,dml})-\Var(\hat{\tau}_{dml}) \right)
\end{split}
\]
We also can see that
\[
\begin{split}
    \Var(\hat{\tau}_{dml})
    &=\left(\dfrac{1}{K}+\dfrac{K-1}{K}\rho_K\right)\Var(\hat{\tau}_{k,dml}),
\end{split}
\] and by law of total variance, 
\[
\begin{split}
    \Var(\hat{\tau}_{k,dml})
    &=\dfrac{1}{n_g}
    E\Var[Z_i(\hat{\bPsi}_k)\mid \hat{\bPsi}_k] + \Var E[Z_i(\hat{\bPsi}_k)\mid \hat{\bPsi}_k].
\end{split}
\]
Substituting them in to $E\hat{\sigma}_b^2$ gives the following:
\[
\begin{split}
    E\hat{\sigma}^2_b
    &=n_g(1-\rho_K)\Var(\hat{\tau}_{k,dml})\\
    &=n_g(1-\rho_K)(\dfrac{1}{n_g}
    E\Var[Z_i(\hat{\bPsi}_k)\mid \hat{\bPsi}_k] + \Var E[Z_i(\hat{\bPsi}_k)\mid \hat{\bPsi}_k]).
\end{split}
\]

Let $VOE=\Var E[Z_i(\hat{\bPsi}_k)\mid \hat{\bPsi}_k])$, denote the part of variance induce by nuisance estimation, and $EOV=E\Var[Z_i(\hat{\bPsi}_k)\mid \hat{\bPsi}_k]$ denote the variance of stage 2.

\[
\begin{split}
    E(\hat{\sigma}_{cf}^2)&=\bigg(\dfrac{n-K}{n-1} + \dfrac{(K-1)(1 - \rho_k)}{n-1} \bigg) EOV + \bigg(\dfrac{n_g(K-1)(1-\rho_K)}{n-1} \bigg)VOE,
\end{split}
\] and
\[
\Var(\hat{\tau}_{dml})=\bigg(\dfrac{1}{n}+\dfrac{(K-1)\rho_K}{n} \bigg)EOV + \bigg(\dfrac{1}{K}+\dfrac{(K-1)\rho_K}{K} \bigg)VOE.
\]
Therefore, we have that
\begin{equation*}
    \begin{split}
        E(\hat{\sigma}_{cf}^2) - n\Var(\hat{\tau}_{dml})&\approx \bigg(\dfrac{(K-1)(1 - \rho_K)}{n-1} - \rho_K (K-1) \bigg) EOV \\
        &+ \bigg(\dfrac{(K-1)(1-\rho_K)}{K} - n_g - n_g \rho_K (K-1) \bigg)VOE,
    \end{split}
\end{equation*}
And the approximation stems from treating terms such as $n$, $n-1$, or $n-K$ as equivalent when canceling out terms. To obtain the final expression seen in the approximation in the manuscript, one can additionally remove terms that necessarily converge to zero. For example, the first term in the constant for EOV is $(K-1)(1 - \rho_K) / (n-1)$, which clearly converges to zero due to the $n-1$ in the denominator and the fact that EOV should be a finite constant. Less clear is the first term in the constant for the VOE term, which is simply a constant that does not depend on the sample size. However, VOE should converge to zero because it represents the variability in the parameter estimates, which should decrease asymptotically and therefore this term disappears as well. 

\section{Additional simulation results}

\begin{figure}[!htbp]
    \centering
    \includegraphics[width=0.98\linewidth]{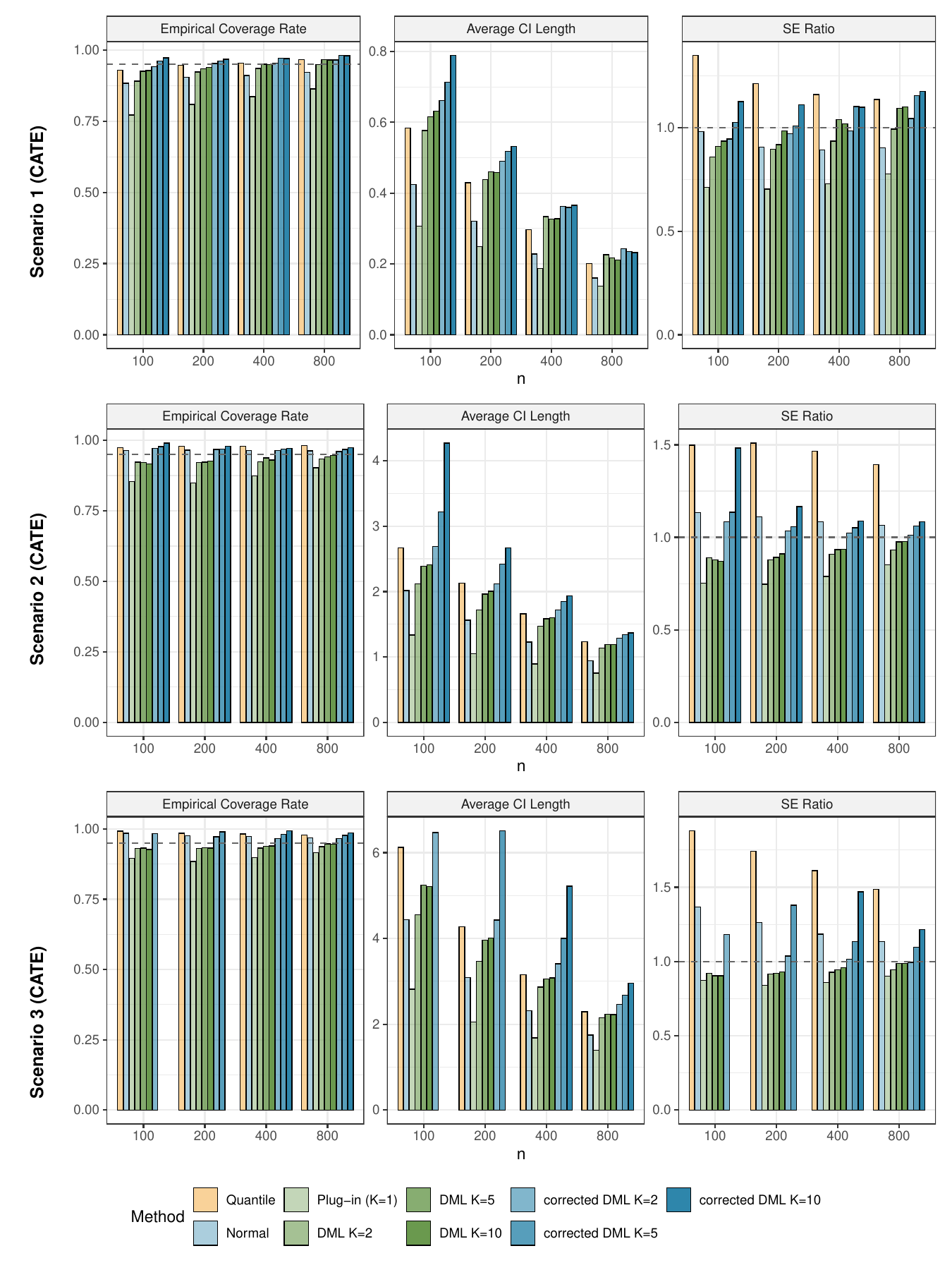}
    \caption{Inferential performance for CATE estimation across three simulation scenarios.  Dashed horizontal lines indicate the nominal coverage level ({0.95}) for ECR and the target ratio ({1.0}) for SE ratio.}
    \label{fig: inference plots for CATE}
\end{figure}

In this section we include additional simulation results that were excluded from Section 6.2 for brevity. Here we include inferential results for the CATE, along with point estimation results for both the ATE and CATE. Specifically, Figure \ref{fig: inference plots for CATE} shows the performance of the proposed approaches for performing inference on the CATE. Largely the results mirror those seen for the ATE in the manuscript, which is that 1) cross-fitting is important, given that the Normal approach without cross-fitting does not attain nominal coverage levels, and 2) the standard cross-fitted estimator of the variance tends to underestimate uncertainty and the proposed correction leads to well-calibrated inference. 

\begin{figure}[!htbp]
    \centering
    \includegraphics[width=0.98\linewidth]{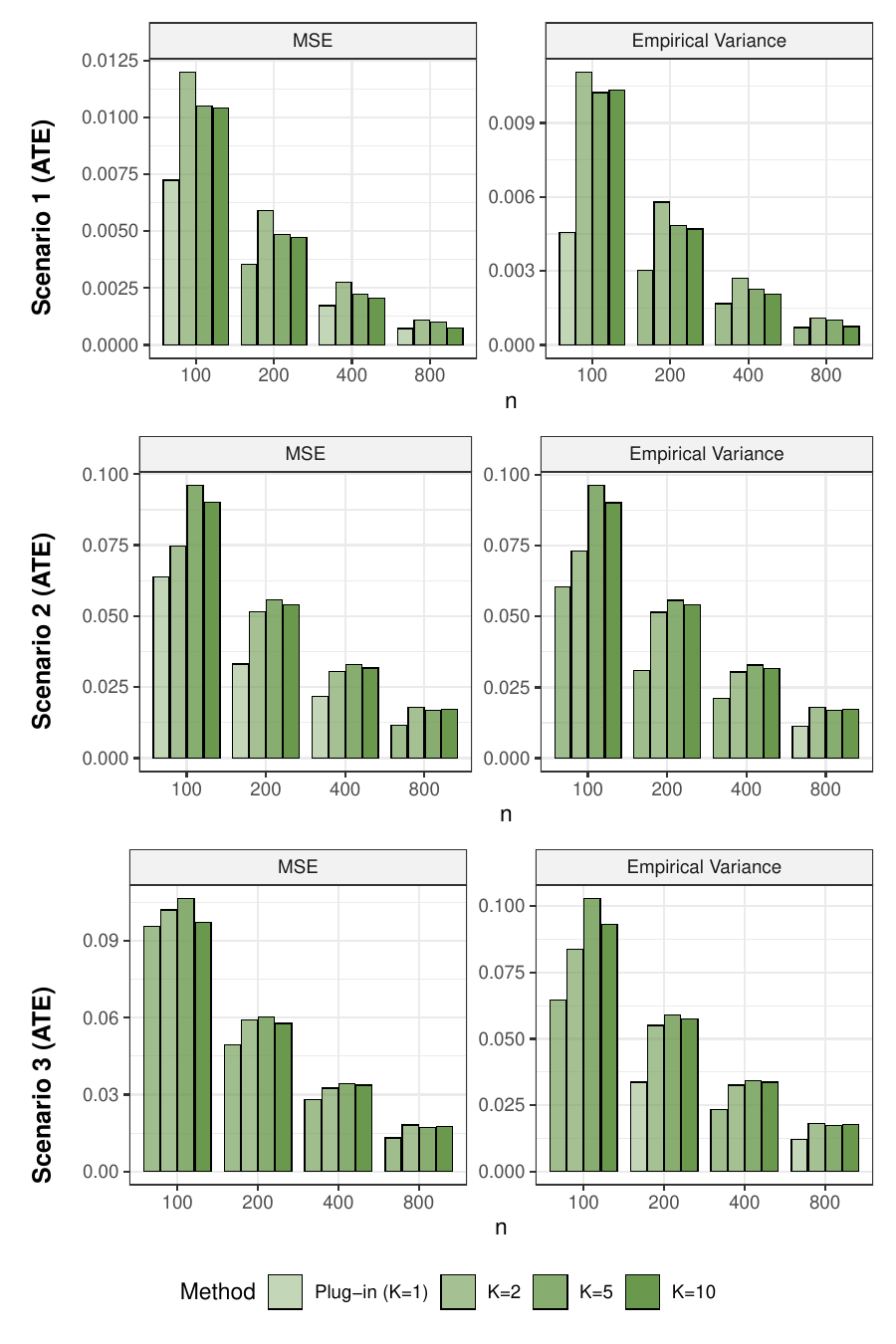}
    \caption{Point estimation performance for the ATE across three simulation scenarios. }
    \label{fig: estimator plots for ATE}
\end{figure}

\begin{figure}[!htbp]
    \centering
    \includegraphics[width=0.98\linewidth]{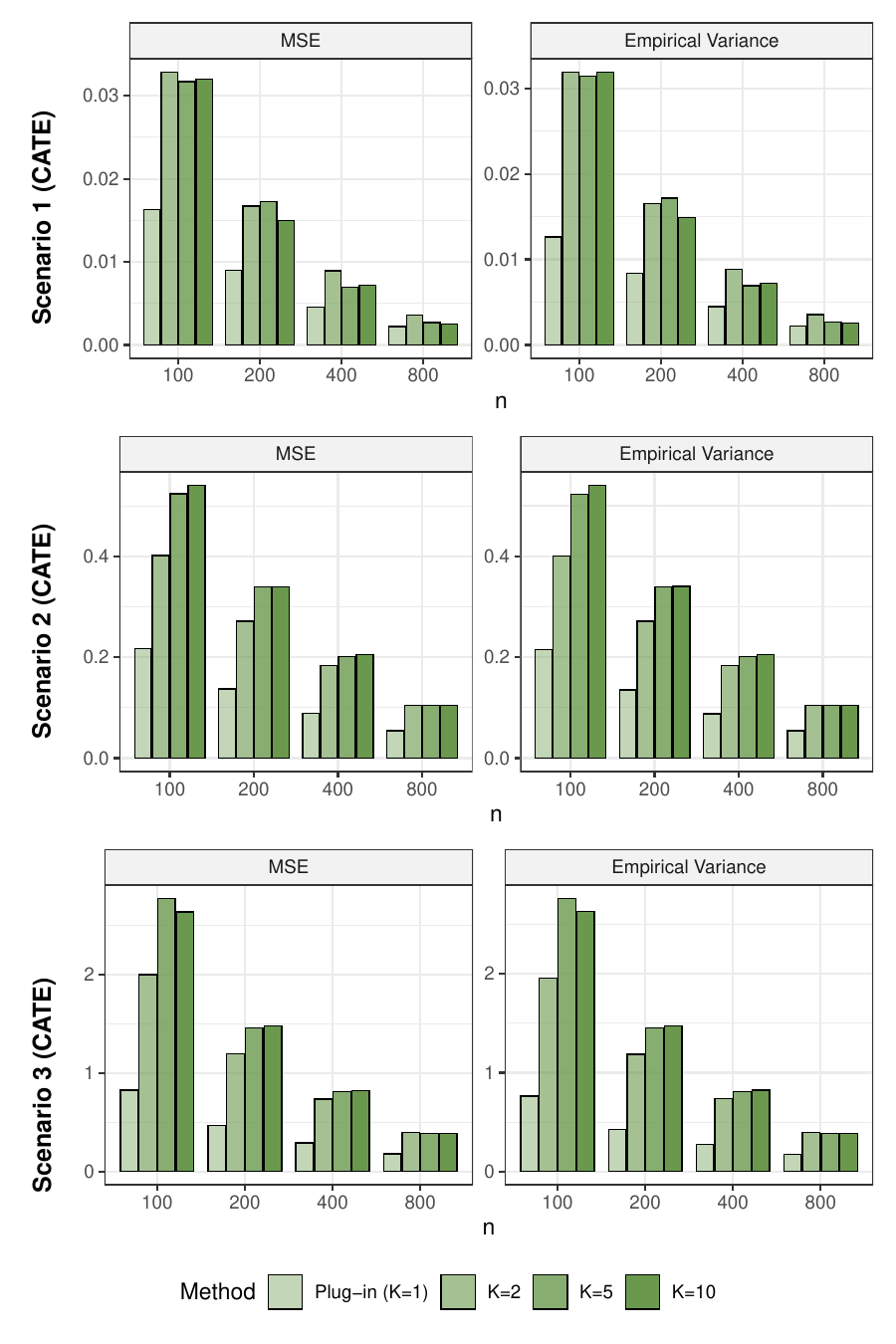}
    \caption{Point estimation performance for the CATE across three simulation scenarios. }
    \label{fig: estimator plots for CATE}
\end{figure}

In terms of point estimation, Figures \ref{fig: estimator plots for ATE} and \ref{fig: estimator plots for CATE} show that for small sample sizes, the plug-in estimators using the full sample for nuisance estimation generally achieve the smallest MSE and empirical variance. For instance, in the third row of Figure \ref{fig: estimator plots for CATE}, when $n=400$, the MSE without sample splitting is 0.311, which is 63.2\% smaller than the second smallest MSE, 0.845. However, the bias without cross-fitting is non-negligible, with mean squared bias equal to 0.021. Using the full data for nuisance estimation can substantially reduce the MSE but may suffer from overfitting. For example, in the third row of Figure \ref{fig: estimator plots for ATE}, when $n=100$, the estimator without cross-fitting has a mean squared bias of 0.026, which is substantial relative to the empirical variance of 0.058. In contrast, 10-fold cross-fitting substantially reduces the bias, yielding a mean squared bias of 0.005 with an empirical variance of 0.096. 

\section{Additional data analyses}
\label{app:data-sets}

\subsection{Main results}

\begin{figure}[!htbp]
    \centering
    \includegraphics[width=0.98\linewidth]{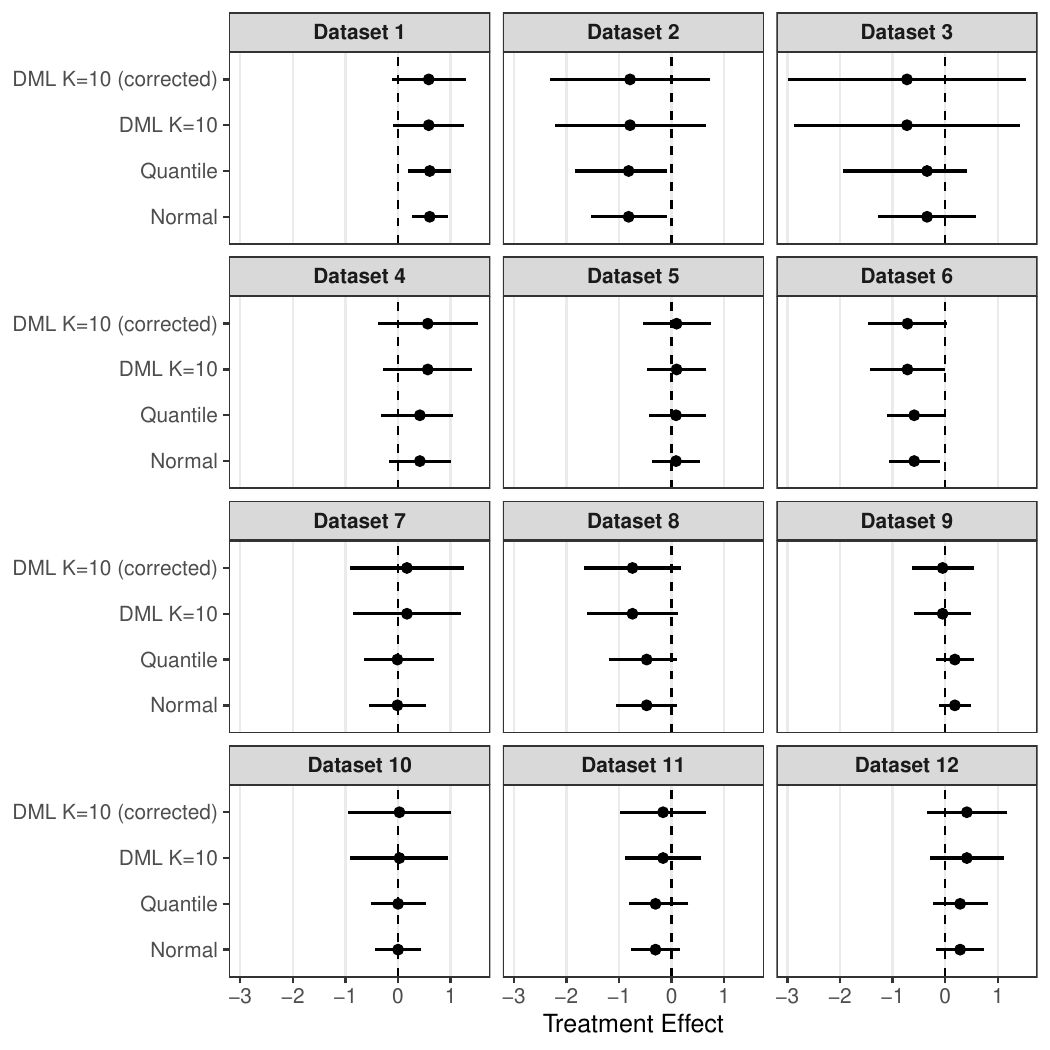}
    \caption{Point estimates and 95\% confidence intervals across all data sets and estimators. }
    \label{fig:ResultsPublic}
\end{figure}

In this section, we explore a range of publicly available data sources that all have a binary treatment, continuous outcome, and a vector of pre-treatment covariates. Details of the individual data sets can be found at the end of this section, but first we summarize the key points. There are a range of sample sizes and covariate dimensions found across the data sets, but the number of covariates in all data sets is small to moderate with $p$ ranging from 8 to 65. Given that the impact of parameter uncertainty is greatest in finite samples, we explore a random subset of each dataset and vary the size of this subset $n \in \{ 100, 500\}. $ Two of the data sets have sample sizes between 200 and 500, and are therefore excluded whenever we show results for $n=500$. Figure \ref{fig:ResultsPublic} shows the point estimates and corresponding 95\% confidence intervals for all estimators and data sets when $n=100$. We see that there is some variability in the point estimates themselves due to differences between cross-fitted estimators and those not using cross-fitting. Of more relevance to this article is uncertainty quantification, where we can see that the corrected versions of the DML estimator have wider confidence intervals than those that do not include the correction. On average, across the twelve data sets, the interval widths of the corrected DML estimators are 8\% larger than those without the correction. When the sample size is increased to 500 this issue is still present, though less so, with an average ratio of 1.04. This shows that the importance of uncertainty quantification becomes less as the sample size grows, which is expected given that our results are most useful in finite-sample settings. Another interesting finding is that the Quantile approach, which performed well in terms of interval coverage in the simulations, has significantly smaller interval widths than the corrected DML estimator, which was the other estimator to perform well across simulation scenarios. This shows that the Quantile approach, by not cross-fitting, tends to lead to estimates with much smaller variance. While it is more susceptible to bias because of the lack of cross-fitting, it still performs well with respect to inference because of its conservative intervals, and seems to be a useful approach with both good point estimation and inferential properties. 

\subsection{Description of data sets}

We assembled twelve publicly available data sets with a binary treatment
$T$, an outcome $Y$, and a vector of adjustment covariates $X$.
For each data set, we retained observations with complete information on the selected treatment, outcome, and covariates, after identifying
documented missing-value codes. No additional imputation was performed.
Categorical covariates were represented by reference-category indicators, and constant covariates were removed. Below, $n$ denotes the resulting sample size and $p$ denotes the number of covariate columns after encoding, excluding an intercept. Thus, $p$ need not equal the number of distinct underlying characteristics or the rank of the covariate matrix. We now summarize each data set below:

\subsubsection{Right-heart catheterization}
\label{app:data-rhc}

The right-heart catheterization data were obtained from the public
Vanderbilt/HBIostat repository. They originate from the SUPPORT study of
critically ill patients at five US medical centers and were analyzed by
Connors et al.\ (1996).\footnote{Data source and documentation:
\url{https://hbiostat.org/data/repo/rhc}.}
We defined $T=1$ for patients who received right-heart catheterization on
the first study day and $T=0$ otherwise. The outcome $Y$ indicates death
within 30 days. The covariates summarize demographic and socioeconomic
characteristics, insurance coverage, primary diagnosis, comorbidities,
functional status, illness severity, vital signs, laboratory measurements,
and day-one do-not-resuscitate status. Extensively missing secondary
diagnosis, activities-of-daily-living, and urine-output fields were omitted;
zero recorded weight was treated as missing. The resulting sample has
$n=5{,}220$ and $p=65$. 

\subsubsection{NHEFS smoking cessation}
\label{app:data-nhefs}

The smoking-cessation data comes from the
\texttt{causaldata} R package, downloaded through the Rdatasets repository.
The data is derived from the National Health and Nutrition Examination
Survey I Epidemiologic Follow-up Study (NHEFS) and is used in Hern\'an and
Robins' \emph{Causal Inference: What If}.\footnote{Extract documentation:
\url{https://search.r-project.org/CRAN/refmans/causaldata/html/nhefs.html}.
Original study: \url{https://wwwn.cdc.gov/nchs/nhanes/nhefs/}.}
The treatment indicates smoking cessation between baseline and the 1982
follow-up ($T=1$), versus continued smoking ($T=0$). The outcome is weight
change from 1971 to 1982 in kilograms. The covariates summarize baseline
demographics, income, marital status, education, height and weight,
smoking intensity and duration, medical history, medication use,
alcohol use, physical activity, exercise, and cholesterol. Follow-up
measurements were excluded from $X$. The complete-case sample has
$n=761$ and $p=58$.

\subsubsection{Coffee-production information leaflet}
\label{app:data-coffee}

The \texttt{coffeeleaflet} data were obtained from the public CRAN source
mirror of the \texttt{causalweight} R package. The data concern Bulgarian
high-school and university students surveyed in 2015 and are attributed
to Faldzhiyskiy and Huber's study of information about coffee production
and environmental awareness.\footnote{Source documentation:
\url{https://search.r-project.org/CRAN/refmans/causalweight/html/coffeeleaflet.html}.}
The treatment indicates receipt of an environmental-information leaflet
about coffee production ($T=1$), compared with the control condition
($T=0$). The outcome is awareness of waste generated by coffee production,
scored from 1 (not aware) to 5 (fully aware). The covariates summarize
student demographics, school grade, nationality and language, parental
age, education and occupation, household circumstances, siblings,
and school and city indicators. Other awareness and purchasing-attitude
responses were excluded. The sample has $n=357$ and $p=56$. 

\subsubsection{R\'esum\'e names and employer callbacks}
\label{app:data-resume}

The \texttt{ResumeNames} data from the \texttt{AER} R package were
downloaded through Rdatasets. They originate from Bertrand and
Mullainathan's (2004) correspondence experiment involving fictitious
r\'esum\'es submitted to job advertisements in Boston and
Chicago.\footnote{Source documentation:
\url{https://search.r-project.org/CRAN/refmans/AER/html/ResumeNames.html}.}
We coded $T=1$ for assignment of an African-American-sounding name and
$T=0$ for assignment of a Caucasian-sounding name, following the source
categories. The outcome indicates an employer callback. The covariates
summarize r\'esum\'e quality, applicant gender, education and employment
history, skills and additional qualifications, city, advertised position,
employer industry, and job requirements. The assigned name itself was
excluded from $X$. After excluding records with unknown industry, the
sample has $n=4{,}066$ and $p=43$. 

\subsubsection{National Job Corps Study}
\label{app:data-job-corps}

We obtained the \texttt{JC} data from the \texttt{causalweight} R package
through its public CRAN source mirror. This extract comes from the US
National Job Corps experimental study described by Schochet, Burghardt,
and Glazerman (2001).\footnote{Source documentation:
\url{https://search.r-project.org/CRAN/refmans/causalweight/html/JC.html}.}
The treatment is randomized assignment to access to Job Corps ($T=1$),
versus assignment to the control group ($T=0$); it does not indicate
actual participation. The outcome is weekly earnings in the fourth year
after assignment, in the source monetary units. The covariates summarize
demographics, education and credentials, language, household composition,
prior work and earnings, parental education, childhood welfare receipt,
and baseline health, smoking, and alcohol use. Post-assignment variables
were excluded. Source missingness flags were used to identify incomplete
records before removing those flags from $X$. The complete-case extract
has $n=2{,}101$ and $p=30$.

\subsubsection{Retail coupon campaign}
\label{app:data-retail}

The \texttt{couponsretailer} data were obtained from the public CRAN
source mirror of the \texttt{causalweight} R package. They describe the
retail coupon campaigns analyzed by Langen and Huber
(2023).\footnote{Source documentation:
\url{https://search.r-project.org/CRAN/refmans/causalweight/html/couponsretailer.html}.
Study: \url{https://doi.org/10.1371/journal.pone.0278937}.}
We restricted the data to the first campaign period, yielding one
observation per customer. The treatment indicates receipt of any coupon
during that campaign ($T=1$), versus no coupon ($T=0$). The outcome is
average daily spending during the campaign, in the source monetary units.
The retained covariates summarize age group, marital status, housing
tenure, family size, income group, prior-period spending, and prior
purchases across product categories. After
complete-case restriction, $n=431$ and $p=28$.

\subsubsection{ACTG 175 HIV therapy}
\label{app:data-actg175}

The \texttt{ACTG175} data were obtained from the public CRAN source mirror
of the \texttt{speff2trial} R package. They originate from the AIDS Clinical
Trials Group Study 175 reported by Hammer et al.\
(1996).\footnote{Source documentation:
\url{https://search.r-project.org/CRAN/refmans/speff2trial/html/ACTG175.html}.}
We retained the randomized zidovudine-plus-didanosine arm ($T=1$) and
zidovudine-alone arm ($T=0$). The outcome is CD4 T-cell count at
$20\pm5$ weeks, measured in cells per cubic millimeter. The covariates
summarize baseline demographics, weight, hemophilia and behavioral risk
history, functional status, previous antiretroviral exposure, symptom
status, and baseline CD4 and CD8 counts. Post-randomization measurements
and treatment-discontinuation indicators were excluded from $X$.
The two-arm sample has $n=1{,}054$ and $p=16$.

\subsubsection{Pennsylvania reemployment bonus}
\label{app:data-penn-bonus}

The Pennsylvania Reemployment Bonus Experiment data were obtained from
the public \texttt{DMLonGitHub} replication repository. We followed the
arm-selection and outcome transformation used in the DoubleML example,
based on Bilias (2000) and Chernozhukov et al.\
(2018).\footnote{Data:
\url{https://raw.githubusercontent.com/VC2015/DMLonGitHub/master/penn_jae.dat}.
Preparation reference:
\url{https://docs.doubleml.org/dev/examples/double_ml_bonus_data.html}.}
The treatment compares assignment to experimental bonus arm 4 ($T=1$)
with assignment to control arm 0 ($T=0$); other arms were excluded.
The outcome is the natural logarithm of the supplied first
unemployment-spell duration in weeks. The covariates summarize sex,
race, dependent categories, enrollment quarter, age group,
durable-manufacturing employment, and unemployment-office groups.
The resulting sample has $n=5{,}099$ and $p=15$.

\subsubsection{Legislator email responses}
\label{app:data-legislator}

The \texttt{black\_politicians} data from the \texttt{causaldata} R package
were downloaded through Rdatasets. They originate from Broockman's
(2013) field experiment on US legislators' responses to emails
purportedly sent by Black constituents or
nonconstituents.\footnote{Source documentation:
\url{https://search.r-project.org/CRAN/refmans/causaldata/html/black_politicians.html}.}
The treatment indicates an email described as coming from outside the
legislator's district ($T=1$), rather than within the district ($T=0$).
The outcome indicates whether the legislator responded. The covariates
summarize legislator race, party and chamber, district population,
racial composition, urbanization and household income, region, and the
state's Squire index. The sample has $n=5{,}593$ and $p=12$.

\subsubsection{Maternal smoking and infant birthweight}
\label{app:data-birthweight}

We obtained the \texttt{cattaneo2} birthweight data from Stata Press. \footnote{Data source:
\url{https://www.stata-press.com/data/r18/cattaneo2.dta}.}
We defined $T=1$ for maternal smoking during pregnancy and $T=0$ for
nonsmoking. The outcome is infant birthweight in grams. The covariates
summarize parental age, education, race and Hispanic ethnicity, maternal
marital status and foreign birth, and prior reproductive history,
including first-birth status and previous neonatal deaths. Prenatal-care
variables and alcohol consumption during pregnancy were excluded to
avoid incorporating potentially concurrent or downstream behaviors.
Records with a reported paternal age of zero were treated as incomplete.
The resulting sample has $n=4{,}348$ and $p=12$.

\subsubsection{401(k) eligibility and financial assets}
\label{app:data-pension}

The 401(k) data were obtained from the public \texttt{DMLonGitHub}
replication repository. They are an extract of the 1991 Survey of Income
and Program Participation used in the literature on 401(k) eligibility,
including Abadie (2003) and Chernozhukov et al.\
(2018).\footnote{Data:
\url{https://raw.githubusercontent.com/VC2015/DMLonGitHub/master/sipp1991.dta}.
Adjustment specification:
\url{https://docs.doubleml.org/stable/workflow/workflow.html}.}
The treatment indicates employer-provided 401(k) eligibility ($T=1$),
versus ineligibility ($T=0$). The outcome is net total financial assets
in the source dollar units. Following the DoubleML specification, the
covariates summarize demographics, education, family composition and
earnings, income, homeownership, and other retirement-plan coverage or
participation. Actual 401(k) participation was excluded from $X$.
The sample has $n=9{,}915$ and $p=9$. 

\subsubsection{Catholic high-school attendance}
\label{app:data-catholic}

The \texttt{catholic} data from the \texttt{wooldridge} R package were
downloaded through Rdatasets. This is a publicly released subset of the
Catholic-schooling data used by Altonji, Elder, and Taber
(2005).\footnote{Source documentation:
\url{https://search.r-project.org/CRAN/refmans/wooldridge/html/catholic.html}.}
The treatment indicates attendance at a Catholic high school ($T=1$),
versus another high school ($T=0$). The outcome is the standardized
grade-12 mathematics score. The covariates summarize student sex and
race/ethnicity, parental education, family income, and parental Catholic
religious affiliation. Reading scores and graduation outcomes were
excluded from $X$. The sample has $n=7{,}430$ and $p=8$.

\end{appendix}

\bibliographystyle{imsart-number} % Style BST file (imsart-number.bst or imsart-nameyear.bst)
\bibliography{my}       % Bibliography file (usually '*.bib')

%% or include bibliography directly:
% \begin{thebibliography}{}
% \bibitem{b1}
% \end{thebibliography}

\end{document}